\documentclass[aps,prl,twocolumn,superscriptaddress,floatfix,longbibliography]{revtex4-1}
\usepackage[dvipsnames]{xcolor}
\usepackage{amssymb,amsmath,amsfonts,bm,slashed,soul,ragged2e,graphicx,epstopdf,hyperref,array}
\usepackage[utf8]{inputenc}

\usepackage{colortbl,color,epsfig,subfigure,caption}
\enlargethispage{\baselineskip}
\definecolor{steelblue}{RGB}{25,25,112}
\definecolor{dullblue}{rgb}{0,0.298,0.49}
\definecolor{darkred}{rgb}{0.545,0,0}
\definecolor{blue2}{cmyk}{1, 0.1, 0.1, 0}
\hypersetup{colorlinks,linkcolor={darkred},citecolor={blue},urlcolor={dullblue}}
\DeclareCaptionJustification{justified}{\justifying}
\everymath{\displaystyle} 

\usepackage{comment}
\usepackage{braket}
\usepackage{amsmath}
\usepackage{soul}
\usepackage{makecell}
\usepackage{verbatim}

\usepackage{orcidlink}

\newcommand{\beq}{\begin{equation}}
\newcommand{\eeq}{\end{equation}}
\newcommand{\bea}{\begin{eqnarray}}
\newcommand{\eea}{\end{eqnarray}}

\newcommand{\gsim}{\lower.7ex\hbox{$\;\stackrel{\textstyle>}{\sim}\;$}}
\newcommand{\lsim}{\lower.7ex\hbox{$\;\stackrel{\textstyle<}{\sim}\;$}}

\newcommand{\be}{\begin{equation}}
\newcommand{\ee}{\end{equation}}
\newcommand{\ba}{\begin{eqnarray}}
\newcommand{\ea}{\end{eqnarray}}

\newcommand{\D}{\mathrm{d}}

\RequirePackage[normalem]{ulem}

\makeatletter
\DeclareRobustCommand{\equalcontrib}{\frontmatter@footnote{These authors contributed equally to this work.}}
\makeatother

\begin{document}

\title{High-Permeability Magnetic Materials as Transducers of Exotic Fields}

\author{Yiwei Huang\equalcontrib}
\affiliation{School of Physics, Hefei University of Technology, Hefei 230601, Anhui, China}
\author{Chunlong Li\equalcontrib}
\email{chunlong1024@hfut.edu.cn \,(Corresponding author)}
\affiliation{School of Physics, Hefei University of Technology, Hefei 230601, Anhui, China}
\author{Yu Zhang\,\orcidlink{0000-0001-9415-8252}}
\email{dayu@hfut.edu.cn \,(Corresponding author)}
\affiliation{School of Physics, Hefei University of Technology, Hefei 230601, Anhui, China}
\author{Fei Xue\,\orcidlink{0000-0002-5681-229X}}
\email{xfei.xue@hfut.edu.cn \,(Corresponding author)}
\affiliation{School of Physics, Hefei University of Technology, Hefei 230601, Anhui, China}

\begin{abstract}

Exotic fields associated with ultralight dark matter and spin-dependent fifth forces can couple to electron spins and drive magnetization in magnetic materials. We investigate high-permeability magnetic materials as transducers that convert such fields into physical Maxwell magnetic fields. Within a quasistatic linear-response model for spin-dominated materials, we retain the spatial divergence of the effective spin-coupling field and derive the exact magnetic response at the center of a spherical shell driven by a finite-range monopole--dipole interaction. In the high-permeability limit, the signal amplification factor scales as $(3/2)(\lambda_{\rm C}/r_a)^2e^{r_a/\lambda_{\rm C}}$ for a cavity radius $r_a$ much larger than the interaction range $\lambda_{\rm C}$. In this limit, the dominant Yukawa attenuation is governed by the shorter source-to-inner-surface distance rather than the full source--detector separation, with magnetostatic transmission conveying the signal to the detector. At a fixed source-to-inner-surface distance no larger than the interaction range, the absolute signal gain relative to the direct interaction at the same source--detector separation is maximized at $r_a\simeq4\lambda_{\rm C}$. We further establish a general high-permeability boundary condition for closed shells and recover the exact correspondence with conventional magnetic shielding in the spatially uniform limit relevant to ultralight axion dark matter. These results reveal the crucial role of the spatial structure of exotic fields in magnetic transduction and establish a theoretical framework for exploiting magnetic materials as signal transducers in searches for new physics.

\end{abstract}

\date{\today}

\maketitle
\setcounter{secnumdepth}{2}

\section{Introduction}

Precision measurements of exotic fields coupled to particle spins provide a means of probing physics beyond the Standard Model, including ultralight dark matter and spin-dependent fifth forces \cite{RevModPhys.97.025005,Jiang_2025,Berlin:2024pzi,2015ARNPS..65..485G}. Magnetic materials are widely employed in these experiments, either to suppress environmental magnetic fields \cite{Terrano:2015sna,Bloch:2022kjm,Jiang:2021dby} or as polarized electron-spin sources \cite{PhysRevLett.134.111001,PhysRevLett.111.151802,PhysRevLett.115.201801,PhysRevLett.133.191801}. Beyond these roles, magnetic materials can act as transducers of exotic fields into ordinary magnetic fields. Such transduction is particularly attractive for finite-range fifth-force searches, where the direct signal is strongly attenuated by the Yukawa dependence on source--detector separation.

Throughout this work, we use the term exotic field to refer to the Zeeman-equivalent effective magnetic field $\vec B_a$ representing a nonstandard coupling to electron spins. The gradient coupling of an axion field to electron spins provides a concrete example, but the effective-field description is not restricted to axion mediation. Unlike a Maxwell field, $\vec B_a$ is a representation of the microscopic spin interaction and need not satisfy the magnetostatic Maxwell equations. It can nevertheless drive magnetization in a magnetic material, which in turn generates a physical Maxwell magnetic field. The latter can convey the source-correlated signal without the mediator-dependent Yukawa attenuation. This raises the question of how the spatial structure of an exotic field governs the magnetic response and whether that response can be exploited to enhance the signal at a detector.

Previous studies of axion-related signals have pointed out that magnetization of high-permeability materials can generate a Maxwell magnetic field opposing the effective spin drive inside an enclosed region \cite{JacksonKimball:2016wzv,Gao:2025eye}. Such cancellation is expected for nearly uniform effective fields, as encountered in searches for ultralight axion dark matter. This magnetization response has also been exploited in a SQUID-based search for electron-coupled dark matter \cite{Herbschleb:2026transduction}. In contrast, exotic fields associated with finite-range spin-dependent interactions can exhibit substantial spatial variation, including nonzero divergence in the absence of electromagnetic sources. The induced Maxwell field is then not necessarily a compensating field: its amplitude and direction are determined by the magnetization throughout the material. Understanding this nonlocal response is essential both for interpreting existing searches and for exploiting magnetic materials as signal transducers.

In this work, we develop a quasistatic magnetostatic description of this response, using axion--electron spin coupling to motivate the common linear susceptibility for ordinary and exotic Zeeman-equivalent drives in spin-dominated materials. We retain the divergence of the effective field and obtain an exact analytical solution for a spherical magnetic shell driven by a finite-range monopole--dipole interaction. We show that the high-permeability shell can provide an approximately exponential relative amplification of short-range signals, and that the absolute signal is governed by a shorter Yukawa attenuation distance than in direct detection. Optimization at fixed source-to-inner-surface separation identifies a characteristic cavity radius of about four interaction ranges for maximizing the absolute gain. We then generalize the high-permeability response to closed shells and, as a complementary limiting case relevant to ultralight axion dark matter, establish its correspondence with conventional magnetic shielding through analytical and numerical examples. Our results provide a common framework for magnetic transduction of exotic fields and a geometry-based strategy for enhancing finite-range signals, without assuming a particular mediator beyond the specified effective spin coupling and spatial profile.

\section{Magnetic Response to Exotic Fields}

\subsection{Magnetization response}

As a microscopic example of an exotic spin-dependent interaction, we consider the coupling between the axion field and electron spins, described by the Lagrangian \cite{PhysRevD.88.035023}
\begin{align}
    \mathcal L_{ae}=\frac{g_{aee}}{2m_e}\partial_\mu a\bar{\psi}_e\gamma^\mu\gamma^5\psi_e,
\end{align}
where $g_{aee}$ denotes the axion-electron coupling constant, $m_e$ is the electron mass, $a$ is the axion field, and $\psi_e$ is the electron field. Here, $\gamma^\mu$ and $\gamma^5$ are the Dirac gamma matrices. In the nonrelativistic limit, the spatial gradient of the axion field couples to the electron spin and can be expressed in the form of a Zeeman interaction \cite{PhysRevD.89.043522,Garcon_2018},
\begin{align}
    H_{ae}=-\vec{\mu}_e\cdot\vec{B}_a,\ \vec{B}_a\equiv\frac{g_{aee}}{\gamma_e}\nabla a.
    \label{Hami}
\end{align}
where $\vec{\mu}_e$ is the electron magnetic moment and $\gamma_e$ is the electron gyromagnetic ratio. The quantity \(\vec{B}_a\) can therefore be regarded as an effective magnetic field that parametrizes the coupling of the axion field to the electron spin. Although $\vec{B}_a$ produces a spin interaction analogous to that of an ordinary magnetic field, it is not itself a Maxwell electromagnetic field. The following response argument applies equally to other interactions with the same local Zeeman-like electron-spin Hamiltonian, for which we retain the notation $\vec B_a$.

For a magnetic material in the linear-response regime, an ordinary magnetic field $\vec{H}$ induces a magnetization proportional to the applied field, \(\vec{M}=\chi\vec{H}\), where \(\chi\) is the magnetic susceptibility. Since the axion effective field considered here is extremely weak, its induced magnetization can likewise be described by a linear response, \(\vec{M}_a=\chi_a\vec{B}_a/\mu_0\), where \(\chi_a\) denotes the susceptibility associated with the axion effective field. We argue that, as long as the axion field couples to the electron magnetic moment through the same Zeeman-like Hamiltonian (\ref{Hami}) as an ordinary magnetic field, the two fields should produce the same linear magnetization response. In the following, we examine this equivalence explicitly from the magnetization dynamics described by the Landau--Lifshitz--Gilbert (LLG) equation \cite{1353448,stöhr2006magnetism}.

We consider the collective magnetization dynamics of the material within the single-domain approximation. In this approximation, all spins within a magnetic domain are assumed to remain coherently aligned and can therefore be described by a uniform magnetization vector, \(\vec{M}=M_s\vec{m}\), where \(M_s\) is the saturation magnetization and \(\vec{m}\) is the normalized magnetization direction satisfying \(|\vec{m}|=1\). The Zeeman-like interaction in Eq.\,(\ref{Hami}) implies that the axion effective field exerts the same precessional action on each electron spin as an ordinary magnetic field. Under the single-domain approximation, this microscopic spin torque translates into a collective precession of the magnetization direction, contributing a term of the form \(-\gamma\,\vec{m}\times\vec{B}_a\) to the equation of motion. To account for the dissipative dynamics of the magnetic material, the Gilbert damping term is further included, leading to the LLG equation,
\begin{align}
    \frac{\D \vec{m}}{\D t}=-\gamma \vec{m} \times (\vec{B}_0+\vec{B}_a)+\alpha \vec{m} \times \frac{\D \vec{m}}{\D t},
\end{align}
where $\gamma$ denotes the gyromagnetic ratio and $\alpha$ is the Gilbert damping parameter. $\vec{B}_0$ represents the total effective magnetic field experienced by the magnetization, which includes contributions from the external magnetic field, magnetic anisotropy, exchange interaction, and demagnetization field. The axion effective field $\vec{B}_a$ is treated as an additional perturbing effective field in the LLG equation according to Eq.\,(\ref{Hami}).

In the absence of the axion field, we assume that the magnetic material is in its equilibrium magnetization state, $\vec{m}_0=\hat{z}$, where the equilibrium direction is determined by the static effective magnetic field $\vec{B}_0=B_0\hat{z}$. The axion effective magnetic field is treated as a weak perturbation satisfying $|\vec{B}_a|\ll B_0$. The magnetization direction can therefore be written as
\begin{align}
    \vec{m}=\hat{z}+\delta\vec{m},
\end{align}
where $\delta\vec{m}=(\delta m_x,\delta m_y,0)$ represents the small transverse deviation induced by the axion field. The longitudinal component $\delta m_z$ is a second-order correction due to the normalization condition $|\vec{m}|=1$ and is neglected in the linear-response approximation.  Substituting this expression into the LLG equation and retaining only the first-order terms in $\delta\vec{m}$ and $\vec{B}_a$, we obtain
\begin{align}
    \delta \dot{m}_x &= -\gamma(B_0 \delta m_y-B_{a,y})-\alpha\delta\dot{m}_y, \\
    \delta \dot{m}_y &= \gamma(B_0 \delta m_x-B_{a,x})+\alpha\delta\dot{m}_x.
\end{align}
Solving these coupled equations in the frequency domain gives the transverse magnetization response,
\begin{align}
    \binom{M_x}{M_y}=\frac{\chi_a(\omega)}{\mu_0}\binom{B_{a,x}}{B_{a,y}}
    \label{resp}
\end{align}
where we have used $\vec{M}=M_s\vec{m}$ and the dynamic susceptibility tensor $\chi_a(\omega)$ is given by
\begin{align}
    \chi_a(\omega)=\frac{\mu_0 \gamma M_s}{\left(\omega_0-i \alpha \omega\right)^2-\omega^2}
    \left(
    \begin{array}{cc}
        \omega_0-i \alpha \omega & -i \omega \\
        i \omega & \omega_0-i \alpha \omega
    \end{array}
    \right)
\end{align}
Here the Fourier convention is $e^{-i\omega t}$, and \(\omega_0=\gamma B_0\) is the characteristic precession frequency of the magnetization. The susceptibility obtained above is identical to the conventional dynamic magnetic susceptibility $\chi(\omega)$. Indeed, an ordinary weak magnetic field enters the LLG equation through the same Zeeman torque as the axion effective field, so that replacing \(\vec B_a\) by an ordinary perturbing field leaves the linearized magnetization dynamics unchanged. Therefore, within the single-domain and linear-response approximations, we have $\chi_a(\omega)=\chi(\omega)$.

The frequency dependence of \(\chi(\omega)\) describes the ferromagnetic resonance (FMR) response of the material. When the driving frequency lies within the resonance linewidth determined by the Gilbert damping parameter \(\alpha\) around \(\omega\simeq\omega_0\), the transverse magnetization response is strongly enhanced due to resonant excitation of the magnetization precession. The FMR frequency is determined by the effective internal magnetic field, including contributions from the external field, anisotropy field, and demagnetization field, and typically ranges from MHz to GHz depending on the material properties and magnetic configuration \cite{1948On,coey2010magnetism}. In this work, we consider the non-resonant low-frequency regime relevant to axion effective fields, where \(\omega\ll\omega_0\). In this limit, the dynamic susceptibility becomes frequency independent,
\begin{align}
    \chi(\omega \rightarrow 0)=\frac{\mu_0 \gamma M_s}{\omega_0}
    \left(
    \begin{array}{ll}
        1 & 0 \\
        0 & 1
    \end{array}
    \right).
\end{align}
This is the static transverse susceptibility of the single-domain model; it is not a quantitative prediction for the macroscopic susceptibility of a soft magnetic material.

In practical soft magnetic materials, such as $\mu$-metal and permalloy, the low-frequency response generally involves domain rotation and domain-wall displacement \cite{BERTOTTI1998255,cullity2011introduction,stöhr2006magnetism}. The equivalence of the Zeeman-like driving terms motivates the same response to ordinary and axion effective fields, provided that the magnetic moment is predominantly spin derived and that the response is local, linear, and quasistatic. We therefore adopt an isotropic macroscopic susceptibility $\chi_a\simeq\chi$, with $\chi$ including the domain-wall contribution. Throughout the magnetostatic analysis below, we take $\chi_a=\chi$ within this model, so that
\begin{align}
    \vec{M}_a=\chi\vec{B}_a/\mu_0.
    \label{arem}
\end{align}
This susceptibility describes the response to the local driving field, rather than the apparent susceptibility of a finite sample including its macroscopic demagnetizing field. Orbital contributions, nonlocal response, and dissipative effects are beyond the present model.

\subsection{Magnetostatic equations}

Having established the constitutive response to the exotic field, we now determine the physical electromagnetic fields $\vec{B}$ and $\vec{H}$ generated by the magnetization. These fields obey the conventional Maxwell equations. In the magnetostatic limit and in the absence of free currents, the magnetic field can be described by a scalar potential,
\begin{align}
    \nabla\cdot\vec{B}=0,\ \vec{H}=-\nabla\Phi,
    \label{Maxwell}
\end{align}
where $\Phi$ denotes the magnetic scalar potential. We denote the potential inside and outside the magnetic material by $\Phi_{\rm in}$ and $\Phi_{\rm out}$, respectively.

In the linear-response regime, the magnetization driven by the Maxwell field is $\vec M(\vec H)=\chi\vec H$. As suggested by the preceding microscopic argument and consistent with Ref.\,\cite{Gao:2025eye}, the magnetization $\vec M_a$ in Eq.\,(\ref{arem}) can be treated as a prescribed remanent-magnetization contribution in the magnetostatic problem, since it arises independently of the Maxwell field $\vec H$. The total magnetic flux density is therefore given by
\begin{equation}
    \vec B=\mu_0\left[\vec H+\vec M(\vec H)+\vec M_a\right]=\mu_0(1+\chi)\vec H+\chi\vec B_a,
    \label{B-H}
\end{equation}
where the relative permeability is $\mu_r=1+\chi$. According to Eqs.\,(\ref{Maxwell},\ref{B-H}), we obtain
\begin{equation}
    \mu_0\nabla^2\Phi_{\text{in}}=\frac{\chi}{1+\chi}\nabla\cdot \vec{B}_a.
    \label{lapla-in}
\end{equation}
Outside the magnetic material, where no magnetization is present $\vec{B}=\mu_0\vec{H}$, Eq.\,(\ref{Maxwell}) gives the Laplace equation,
\begin{align}
    \nabla ^2\Phi_{\text{out}}=0.
    \label{lapla-out}
\end{align}
The coupling between the fields inside and outside the magnetic material is determined by the boundary conditions at the interface. In the absence of free surface currents, Maxwell’s equations require the continuity of the tangential component of $\vec H$ and the normal component of $\vec B$, leading to
\begin{align}
    \Phi _{\text{in}}&=\Phi _{\text{out}}, \label{bo1} \\
    \mu_0\partial_n\Phi_{\rm out}&=\mu_0(1+\chi)\partial_n\Phi_{\rm in}-\chi\vec{B}_a\cdot\vec{n},
    \label{bo2}
\end{align}
where $\partial_n\equiv\vec n\cdot\nabla$ denotes differentiation along the same interface normal on both sides. In the absence of ordinary applied fields, the magnetic field generated by the magnetization vanishes at spatial infinity.

\section{Response to Spatially Varying Effective Fields}\label{sec:spatial}

For finite-range spin-dependent interactions, the effective field $\vec B_a$ can vary appreciably over the magnetic material, and the divergence term in Eq.~(\ref{lapla-in}) may become significant. In this section, we examine the effect of this term using an analytically solvable spherical-shell model, explore the amplification and optimization of short-range fifth-force signals, and then discuss the high-permeability limit for general closed shells.

\subsection{Magnetic response of a spherical shell}

\begin{figure}[!htbp]
\centering
\includegraphics[width=0.98\columnwidth]{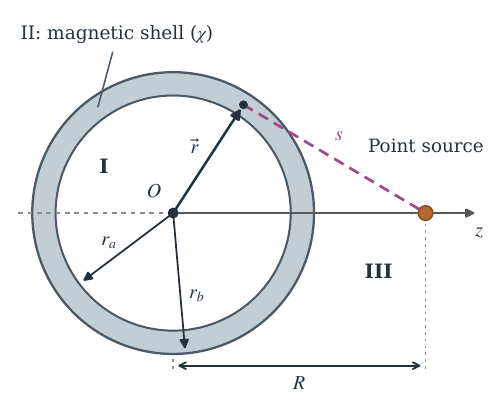}
\caption{Configuration for the finite-range monopole--dipole interaction. A cross section of the spherical magnetic shell (region II, $r_a<r<r_b$) surrounds the vacuum cavity (region I, $r<r_a$). The unpolarized point source is located at $R\hat z$ in region III ($r>r_b$). The position $\vec r$ is measured from the shell center $O$, and the dashed segment denotes the source-to-point distance $s=|\vec r-R\hat z|$. The response is evaluated at $O$. The source position is illustrative.}
\label{fig:yukawasetup}
\end{figure}

We consider the configuration illustrated in Fig.~\ref{fig:yukawasetup}, consisting of a concentric spherical magnetic shell with inner and outer radii $r_a$ and $r_b$ and an unpolarized point source located at $R\hat z$ ($R>r_b>r_a$). The cavity, magnetic shell, and exterior are denoted by regions I, II, and III, respectively, with corresponding scalar potentials $\Phi_{\rm I}$, $\Phi_{\rm II}$, and $\Phi_{\rm III}$.

We measure the position vector $\vec r$ from the geometric center $O$ of the shell. The physical magnetic field in the cavity is $\vec B_{\rm I}(\vec r)=-\mu_0\nabla\Phi_{\rm I}(\vec r)$. An electron-spin detector with the same effective spin coupling responds to both the direct spin interaction and the magnetic field generated by the magnetization, through the total effective field $\vec B_{\rm tot}(\vec r)=\vec B_a(\vec r)+\vec B_{\rm I}(\vec r)$. For other spin species or differential detectors, the two contributions must instead be weighted by their respective couplings and readout responses.

We consider the monopole--dipole interaction $V_{9+10}$ mediated by a light boson between the unpolarized source and an electron spin \cite{PhysRevD.30.130,Bogdan.A.Dobrescu_2006}. As for the gradient coupling in Eq.~(\ref{Hami}), the effective field of this interaction can be represented as the gradient of a scalar function,
\begin{equation}
    \vec B_a=-\mu_0\nabla\Phi_a,
    \label{eq:phia}
\end{equation}
Comparing this definition with Eq.~(\ref{Hami}), $\vec B_a=(g_{aee}/\gamma_e)\nabla a$, we obtain $\Phi_a=-g_{aee}a/(\mu_0\gamma_e)$ up to an additive constant. For axion mediation, $\Phi_a$ is thus proportional to the axion field; more generally, it is a scalar representation of the curl-free effective spin drive rather than an electromagnetic potential. For the point source in Fig.~\ref{fig:yukawasetup}, choosing $\Phi_a$ to vanish at infinity gives the Yukawa form
\begin{equation}
    \Phi_a(\vec r)=K\frac{e^{-s/\lambda_{\rm C}}}{s},\qquad
    s=|\vec r-R\hat z|,
    \label{eq:yukawa}
\end{equation}
where $K$ absorbs the source strength and coupling constants, and $\lambda_{\rm C}$ is the reduced Compton wavelength of the mediator (equal to $\hbar/(m_a c)$ for an axion of mass $m_a$). Away from the source, $\nabla^2\Phi_a=\Phi_a/\lambda_{\rm C}^2$, so $\nabla\cdot\vec B_a=-\mu_0\Phi_a/\lambda_{\rm C}^2$. The effective field is curl free but has nonzero divergence, so this configuration isolates the contribution of the divergence term. We consider the response to the prescribed external source alone, neglecting additional exotic fields sourced by the magnetic material itself.

To quantify the response, we evaluate the fields at the geometric center ($\vec r=0$), where only the dipolar ($l=1$) component of the spherical harmonic expansion contributes. By axial symmetry, only the $z$ components of $\vec B_{\rm I}(0)$ and $\vec B_a(0)$ can be nonzero. Denoting their signed $z$ components by $B_{{\rm I},z}(0)$ and $B_{a,z}(0)$, respectively, we obtain the exact center response (Appendix~\ref{app:yukawa}) as
\begin{equation}
\begin{aligned}
    \frac{B_{{\rm I},z}(0)}{B_{a,z}(0)}={}&-\frac{2\chi}{9(1+\chi)+2\chi^2(1-r_a^3/r_b^3)}\\
    &\times\big\{[3+\chi(1-r_a^3/r_b^3)]F(r_a/\lambda_{\rm C})\\
    &\hspace{2.6em}-3F(r_b/\lambda_{\rm C})\big\}.
\end{aligned}
    \label{eq:yukawaresponse}
\end{equation}
where the dimensionless function $F$ is defined by
\begin{equation}
    F(x)=\frac{3(x\cosh x-\sinh x)}{x^3},\qquad F(0)=1.
    \label{eq:F}
\end{equation}
The ratio in Eq.~(\ref{eq:yukawaresponse}) is independent of the strength and position of the external point source, although these determine the absolute field amplitude and the spatial field distribution away from the center. The corresponding normalized total effective field is $B_{{\rm tot},z}(0)/B_{a,z}(0)=1+B_{{\rm I},z}(0)/B_{a,z}(0)$.

At fixed $r_a/\lambda_{\rm C}$ and $r_b/r_a$, the high-susceptibility limit of Eq.~(\ref{eq:yukawaresponse}) is
\begin{equation}
    \vec B_{\rm I}(0)\longrightarrow-F(r_a/\lambda_{\rm C})\vec B_a(0),\label{eq:highyukawa}
\end{equation}
\begin{equation}
    \vec B_{\rm tot}(0)\longrightarrow[1-F(r_a/\lambda_{\rm C})]\vec B_a(0).
\end{equation}
For $\lambda_{\rm C}\gg r_a$, $F(x)=1+x^2/10+\mathcal O(x^4)$, and the leading finite-range residual at infinite susceptibility is
\begin{equation}
    \vec B_{\rm tot}(0)=-\frac{r_a^2}{10\lambda_{\rm C}^2}\vec B_a(0)+\mathcal O((r_a/\lambda_{\rm C})^4)\vec B_a(0).
\end{equation}
Since $F(x)>1$ for $x>0$, the total effective field at the center is reversed in this limit.

\begin{figure*}[t]
\centering
\includegraphics[width=0.92\textwidth]{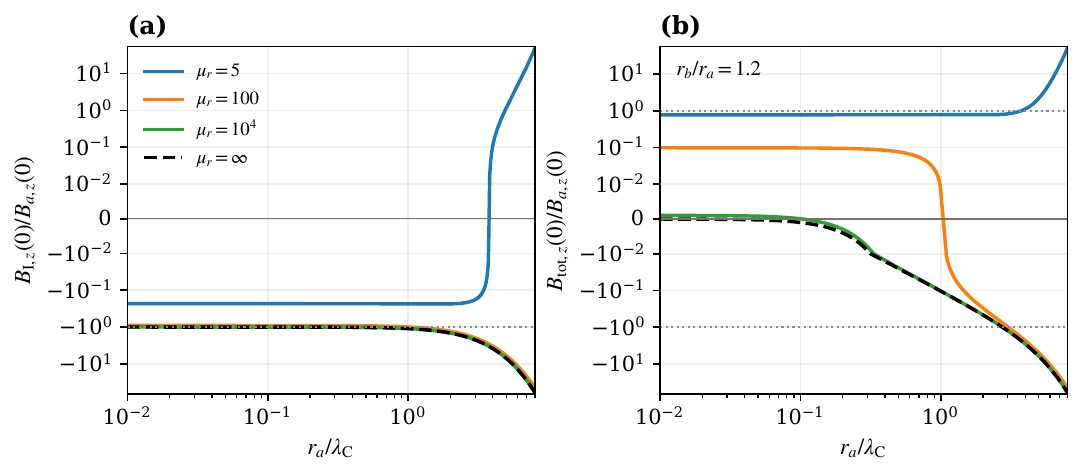}
\caption{Analytical magnetic response of a spherical shell to the monopole--dipole interaction for $r_b/r_a=1.2$ and an external point source. (a) Signed induced Maxwell field and (b) total effective field at the geometric center, normalized to the direct effective field $B_{a,z}(0)$ at that point, as functions of $r_a/\lambda_{\rm C}$. Solid curves correspond to $\mu_r=5$, $10^2$, and $10^4$; dashed black curves show the $\mu_r\to\infty$ limit. Dotted lines indicate $-1$ in (a) and $\pm1$ in (b). Symmetric logarithmic vertical scales retain the sign and resolve the zero crossings (linear near zero).}
\label{fig:yukawa}
\end{figure*}

Fig.~\ref{fig:yukawa} illustrates the dependence of the center response on the interaction range and permeability. For small $r_a/\lambda_{\rm C}$, the induced field is antiparallel to the local effective field, leading to a strong reduction of the total effective field at sufficiently high permeability. At larger $r_a/\lambda_{\rm C}$, the effective field varies more strongly across the shell, and the induced field reflects the spatially distributed magnetization of the entire shell rather than the local effective field at the detector alone. In Eq.~(\ref{eq:yukawaresponse}), the two terms involving $F(r_a/\lambda_{\rm C})$ and $F(r_b/\lambda_{\rm C})$ enter with opposite signs. At finite susceptibility, the latter can dominate for sufficiently short interaction ranges, reversing the direction of the induced field relative to its long-range limit. Depending on the interaction range and permeability, the total effective field at the center can therefore be suppressed, reversed, or enhanced relative to the direct effective field.

\subsection{Amplification of short-range fifth-force signals}\label{sec:amplification}

The enhancement observed in Fig.~\ref{fig:yukawa}(b) suggests that magnetic materials may also act as transducers of short-range spin-dependent interactions. To quantify this effect, we define the fifth-force signal amplification factor at the center as
\begin{equation}
    \mathcal G=\left|\frac{B_{{\rm tot},z}(0)}{B_{a,z}(0)}\right|.
    \label{eq:Gdef}
\end{equation}
Here $\mathcal G>1$ indicates an enhancement relative to the signal in the absence of the shell. In the high-permeability limit, Eq.~(\ref{eq:highyukawa}) gives
\begin{equation}
    \mathcal G=F(r_a/\lambda_{\rm C})-1.
    \label{eq:Gexact}
\end{equation}
For short-range interactions with $r_a/\lambda_{\rm C}\gg1$, the leading asymptotic expression is
\begin{equation}
    \mathcal G\simeq\frac{3}{2}\left(\frac{\lambda_{\rm C}}{r_a}\right)^2\exp\left(\frac{r_a}{\lambda_{\rm C}}\right).
    \label{eq:amplification}
\end{equation}
Retaining the next algebraic term in $F$ and the subtraction of unity in Eq.~(\ref{eq:Gexact}) gives the more accurate approximation
\begin{equation}
\begin{split}
    \mathcal G\simeq{}&\frac{3}{2}\left(\frac{\lambda_{\rm C}}{r_a}\right)^2
    \left(1-\frac{\lambda_{\rm C}}{r_a}\right)\exp\left(\frac{r_a}{\lambda_{\rm C}}\right)-1.
\end{split}
    \label{eq:amplificationnext}
\end{equation}
Fig.~\ref{fig:optimization}(a) compares these approximations with the exact high-permeability result. The signal amplitude exceeds its value in the absence of the shell for $r_a/\lambda_{\rm C}\gtrsim2.76$, and the amplification factor grows approximately exponentially for larger $r_a/\lambda_{\rm C}$. The total effective field is antiparallel to the original effective field at the center. These results take the high-permeability limit before the short-range limit; at fixed finite permeability the response must instead be evaluated using Eq.~(\ref{eq:yukawaresponse}).

The physical origin of this enhancement is that the source couples more strongly to nearby regions of the magnetic shell than to a spin at the cavity center. The resulting magnetization generates a Maxwell magnetic field that is not subject to the Yukawa attenuation of the direct spin interaction. In particular, at fixed geometry and source coupling, $|B_{a,z}(0)|\propto (R^{-2}+\lambda_{\rm C}^{-1}R^{-1})e^{-R/\lambda_{\rm C}}$. Combining this dependence with Eq.~(\ref{eq:amplification}), we find
\begin{equation}
    |B_{{\rm tot},z}(0)|\propto\frac{3\lambda_{\rm C}}{2r_a^2R}\exp\left(-\frac{R-r_a}{\lambda_{\rm C}}\right).
    \label{eq:absolutefifth}
\end{equation}
for $\lambda_{\rm C}\ll r_a$ and $R>r_b$. Thus the exponential attenuation in this limit is governed by the distance from the source to the nearest point on the inner surface, rather than the distance to the detector. We emphasize that the amplification is relative to the direct fifth-force signal and does not eliminate the Yukawa suppression of the absolute signal, which still decreases in the short-range limit at fixed geometry and source strength. The potential improvement in experimental sensitivity also depends on the magnetic noise of the material and the detector response.

\subsection{Optimization of the fifth-force signal enhancement}\label{sec:optimization}

Eq.~(\ref{eq:absolutefifth}) suggests a design principle for using the magnetic shell as a transducer: the source should be sufficiently close to the inner surface that $R-r_a\lesssim\lambda_{\rm C}$, while the detector can be separated from this surface by a distance exceeding the interaction range. The first condition limits the Yukawa attenuation of the drive relevant to the high-permeability cavity response, whereas the second allows the induced Maxwell field to replace a substantial part of the exponentially attenuated direct interaction. For the spherical shell, an actual amplitude enhancement further requires $r_a/\lambda_{\rm C}\gtrsim2.76$. In what follows, we retain the high-permeability limit and fix the interaction range and point-source strength.

We first consider a fixed source--detector distance $R$. In this case, the direct effective field at the center is independent of the shell radius, and maximizing $|B_{{\rm tot},z}(0)|$ is equivalent to maximizing $\mathcal G$. Since $F(r_a/\lambda_{\rm C})$ increases monotonically with $r_a$, the largest signal is obtained by placing the inner surface as close to the source as allowed by the shell thickness and the minimum source--shell separation. The thickness must remain sufficient for the high-permeability approximation to be valid. There is no interior optimum under this constraint.

\begin{figure*}[t]
\centering
\includegraphics[width=0.98\textwidth]{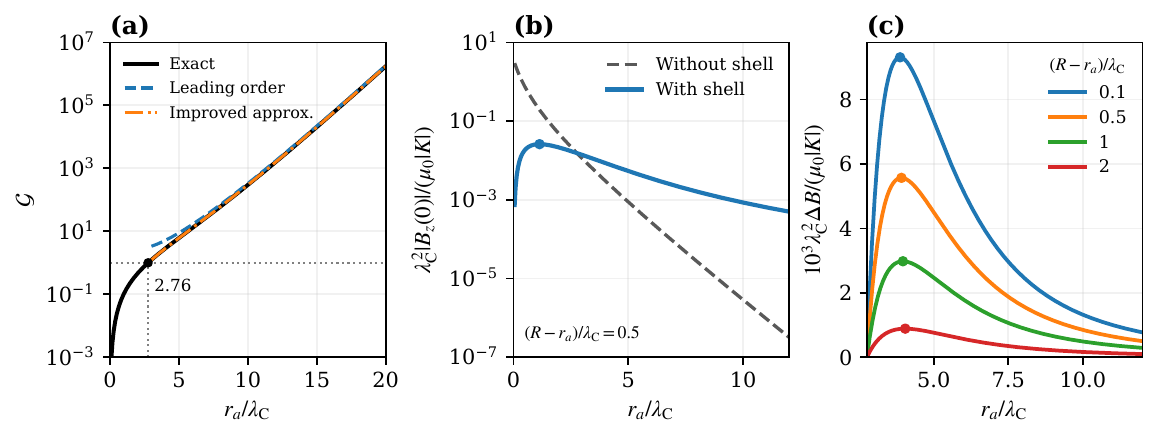}
\caption{Amplification and optimization of the fifth-force signal at high permeability, for fixed interaction range and source strength. (a) Exact amplification factor $\mathcal G$ [Eq.~(\ref{eq:Gexact})] and its leading and improved short-range approximations [Eqs.~(\ref{eq:amplification}) and (\ref{eq:amplificationnext})], shown for $r_a/\lambda_{\rm C}\geq3$ for the approximations. The dotted line and marker indicate $\mathcal G=1$. (b) Direct (dashed) and total (solid) field amplitudes for $(R-r_a)/\lambda_{\rm C}=0.5$, normalized by $\mu_0|K|/\lambda_{\rm C}^2$; the marker denotes the maximum total amplitude. (c) Positive absolute gain $\Delta B$, in units of $10^{-3}\mu_0|K|/\lambda_{\rm C}^2$, for several fixed source-to-inner-surface distances. The markers denote the gain maxima. In (b) and (c), $R-r_a$ is fixed as $r_a$ varies.}
\label{fig:optimization}
\end{figure*}

A different optimization arises when the shell thickness $r_b-r_a$ and the source--outer-surface separation $R-r_b$ are fixed, so that $R-r_a$ is constant while $r_a$ and $R$ vary together. The direct effective field decreases as the detector is moved away from the source, whereas $\mathcal G$ increases. Using Eqs.~(\ref{eq:phia}) and (\ref{eq:yukawa}), the exact direct effective field amplitude at the center is
\begin{equation}
    |B_{a,z}(0)|=\mu_0|K|\left(\frac{1}{R^2}+\frac{1}{\lambda_{\rm C}R}\right)e^{-R/\lambda_{\rm C}}.
    \label{eq:optbare}
\end{equation}
The signal with the shell is $|B_{{\rm tot},z}(0)|=\mathcal G|B_{a,z}(0)|$. To quantify the absolute improvement due to the shell rather than the relative amplification alone, we define the signal gain as
\begin{equation}
\begin{aligned}
    \Delta B&=|B_{{\rm tot},z}(0)|-|B_{a,z}(0)|\\
    &=[F(r_a/\lambda_{\rm C})-2]|B_{a,z}(0)|.
\end{aligned}
    \label{eq:optgain}
\end{equation}
Here the reference is the direct fifth-force signal at the same $R$ for each geometry. A positive $\Delta B$ indicates a genuine increase in field amplitude. The gain vanishes at the amplification threshold $\mathcal G=1$. In the large-radius limit at fixed $R-r_a$, Eq.~(\ref{eq:absolutefifth}) gives $|B_{{\rm tot},z}(0)|\propto r_a^{-3}$, while the direct effective field decreases exponentially. Thus $\Delta B$ also tends to zero at large $r_a$, despite the increasing amplification factor. A maximum of the positive gain must therefore occur at a finite radius. The stationary condition for this maximum is
\begin{equation}
    \frac{F'(r_a/\lambda_{\rm C})}{F(r_a/\lambda_{\rm C})-2}
    =1+\frac{2\lambda_{\rm C}}{R}-\frac{\lambda_{\rm C}}{R+\lambda_{\rm C}}.
    \label{eq:optstationary}
\end{equation}
where $F'(x)=dF(x)/dx$ and $R-r_a$ is held fixed when varying $r_a$. We use the exact expression for $F$ in Eq.~(\ref{eq:F}) in the numerical optimization rather than the short-range approximation. Since $\mu_0|K|/\lambda_{\rm C}^2$ is a common field scale at fixed source strength and interaction range, Fig.~\ref{fig:optimization}(b) shows the dimensionless field amplitude $\lambda_{\rm C}^2|B_z(0)|/(\mu_0|K|)$, with $B_z(0)$ representing either $B_{a,z}(0)$ or $B_{{\rm tot},z}(0)$. Fig.~\ref{fig:optimization}(c) shows the corresponding dimensionless gain $10^3\lambda_{\rm C}^2\Delta B/(\mu_0|K|)$, where the factor of $10^3$ is used for readability.

Fig.~\ref{fig:optimization}(b) shows that the total signal initially increases with the shell radius, reaches a maximum, and then decreases much more slowly than the direct signal. Fig.~\ref{fig:optimization}(a) illustrates that a large relative amplification does not by itself identify the optimal geometry. For example, when $(R-r_a)/\lambda_{\rm C}=0.5$, the total signal is maximal at $r_a/\lambda_{\rm C}\simeq1.13$, where $\mathcal G\simeq0.135$; this configuration still suppresses the signal relative to the case without the shell at the same $R$. By contrast, Fig.~\ref{fig:optimization}(c) shows a maximum positive gain at $r_a/\lambda_{\rm C}\simeq3.92$, with $\mathcal G\simeq2.66$. For $(R-r_a)/\lambda_{\rm C}=0.1$, $0.5$, and $1$, the gain is maximal at $r_a/\lambda_{\rm C}\simeq3.87$, $3.92$, and $3.97$, respectively, with amplification factors of about $2.56$, $2.66$, and $2.77$. For the examined distances no larger than the interaction range, the characteristic design scale for maximizing the absolute gain is
\begin{equation}
    r_a^{\rm opt}\simeq4\lambda_{\rm C}\quad (R-r_a\lesssim\lambda_{\rm C}).
    \label{eq:optimalradius}
\end{equation}
At larger fixed distances the maximum gain decreases substantially, as the source couples less effectively to the shell. These results illustrate the importance of minimizing the distance over which the exotic interaction must act and using the induced Maxwell field for the remaining signal transmission. The optimization concerns field amplitudes relative to a detector without the shell at the same source--detector distance, not an unconstrained detector that can be placed arbitrarily close to the source. Finite permeability, practical shell thickness, and magnetic noise must be included to optimize the experimental sensitivity.

\subsection{General high-permeability limit for closed shells}

An interesting feature of Eq.~(\ref{eq:highyukawa}) is that the high-permeability response is independent of the outer radius $r_b$. This property can be generalized to other closed-shell geometries. As shown in Appendix~\ref{app:closed}, for a connected magnetic shell enclosing a closed cavity and driven by a curl-free effective field, the high-permeability limit is characterized by the following condition on the inner surface:
\begin{equation}
    \left.\left(\Phi_{\rm I}+\Phi_a\right)\right|_{\text{inner surface}}=\mathrm{const.}
    \label{eq:innerlimit}
\end{equation}
Together with $\nabla^2\Phi_{\rm I}=0$ inside the cavity, this condition uniquely determines the induced magnetic field from the distribution of $\Phi_a$ on the inner surface, independently of the outer geometry of the shell.

If $\Phi_a$ also satisfies the Laplace equation inside the cavity, then $\Phi_{\rm I}+\Phi_a$ satisfies the Laplace equation with a constant boundary value and is therefore constant throughout the cavity. Consequently, $\vec B_{\rm I}\rightarrow-\vec B_a$. This result applies not only to spatially uniform effective fields but also to spatially varying effective fields with zero divergence and zero curl. For the finite-range interaction considered above, however, $\nabla^2\Phi_a=\Phi_a/\lambda_{\rm C}^2$, and complete cancellation throughout the cavity is no longer possible, although cancellation at individual points may still occur.

We next examine the relationship between the magnetic response to a divergence-free effective field and conventional magnetic shielding, focusing on the spatially uniform limit.

\section{Spatially Uniform Effective Fields and Ordinary Magnetic Shielding}\label{sec:uniform}

For ultralight axion dark matter, the spatial variation of the effective field is characterized by the axion wave vector, with $k_a^{-1}=\hbar/(m_a v_a)$ and a characteristic Galactic velocity $v_a\sim10^{-3}c$ \cite{PhysRevD.84.055013}. When the size of the magnetic enclosure is much smaller than $k_a^{-1}$, the spatial variation of $\vec B_a$ is negligible, and the divergence term in Eq.~(\ref{lapla-in}) can be neglected. In this section, we consider this spatially uniform limit and denote the effective field magnitude by $B_a=|\vec B_a|$.

\subsection{Exact correspondence with conventional shielding}\label{sec:ordinarymap}

The response to a uniform effective field is directly related to conventional magnetic shielding at any permeability. Consider an ordinary uniform magnetic field $\vec B_{\rm ext}=\vec B_a$ imposed in the absence of the shield. Denote by $\vec H$ the Maxwell field produced by the axion-driven magnetization alone, and by $\vec H^{\rm ord}$ the total Maxwell field in the corresponding conventional shielding problem. Define
\begin{equation}
    \vec H^{\rm ord}=\vec H+\vec B_a/\mu_0.
    \label{eq:shiftH}
\end{equation}
Inside the magnetic material the constitutive response becomes $\vec M(\vec H)+\vec M_a=\chi\vec H^{\rm ord}$. By Eq.~(\ref{B-H}), the magnetic flux density corresponding to $\vec H^{\rm ord}$ is $\vec B+\vec B_a$ both inside and outside the material. Because $\vec B_a$ is uniform, this shift preserves the source-free Maxwell equations and the interface conditions. Moreover, for a finite shield, $\vec B\to0$ at infinity, so the shifted field approaches the imposed ordinary field $\vec B_a$. By uniqueness of the magnetostatic solution, the total effective field $\vec B_{\rm tot}=\vec B_a+\vec B_{\rm I}$ in the cavity is thus identical to the residual magnetic field in the corresponding conventional shielding problem. For a direction and observation point where the residual ordinary field is collinear with the applied field, the conventional scalar shielding factor $S$ gives
\begin{equation}
\begin{aligned}
    \vec B_{\rm tot}&=\vec B_a/S,\\
    \vec B_{\rm I}&=-\left(1-\frac{1}{S}\right)\vec B_a.
\end{aligned}
    \label{eq:ordinarymap}
\end{equation}
The same quasistatic conversion relation for electron-coupled dark matter was obtained in Appendix~B of Ref.~\cite{Herbschleb:2026transduction}. The equivalence concerns the total electron-spin drive, not the physical nature of $\vec B_a$.

For a uniform effective field, $\Phi_a=-\vec B_a\cdot\vec r/\mu_0$ is harmonic. The closed-cavity result of Sec.~\ref{sec:spatial} (Appendix~\ref{app:closed}) therefore gives $\vec B_{\rm I}\to-\vec B_a$ as $\chi\to\infty$, independently of the detailed shape or thickness of a closed shell of fixed nonzero thickness. This correspondence identifies the finite-permeability correction with the conventional residual field, which remains geometry dependent.

For finite open-ended shells, ordinary fields can penetrate through the openings even at very large permeability, and complete cancellation is not guaranteed. The amount of cancellation is governed by the conventional field transmission at the observation point. Thus the geometry-independent leading induced field applies to closed shells (and the transverse infinite-cylinder case), whereas finite-permeability corrections and open-end leakage retain geometry dependence. The analytical examples below illustrate both the closed-shell limit and the dependence on field orientation for a geometry without end caps.

\subsection{Analytical results for simple shield geometries}

For a confocal triaxial ellipsoidal shell, the inner and outer boundaries are labeled by the ellipsoidal coordinates $\lambda_a$ and $\lambda_b$. For $\vec B_a$ parallel to a principal axis, the cavity field is uniform. The solution, derived in Appendix~\ref{app:ellipsoid}, is
\begin{align}
    \vec B_{\rm I}&=-\frac{\mathcal A\chi^2+\mathcal B\chi}{\mathcal A\chi^2+\mathcal C\chi+\mathcal D}\vec B_a\nonumber\\
    &=-\vec B_a-\frac{\mathcal B-\mathcal C}{\mathcal A\chi}\vec B_a+\mathcal O(\chi^{-2})\vec B_a.
    \label{ellsol}
\end{align}
The geometry-dependent coefficients $\mathcal A$, $\mathcal B$, $\mathcal C$, and $\mathcal D$ are given in Eq.~(\ref{coefficients}). The response to an arbitrarily oriented uniform field follows by superposition of the three principal-axis solutions, with the corresponding coefficients for each direction. The prolate spheroidal and spherical limits are given in Appendix~\ref{app:limits}; the spherical result also follows from Eq.~(\ref{eq:yukawaresponse}) by taking $F(r_a/\lambda_{\rm C}),F(r_b/\lambda_{\rm C})\to1$.

For an infinitely long cylindrical shell with inner and outer radii $\rho_a$ and $\rho_b$, and a uniform transverse effective field, the result is
\begin{align}
    \vec B_{\rm I}&=-\frac{\chi^2(1-\rho_a^2/\rho_b^2)}{4(1+\chi)+\chi^2(1-\rho_a^2/\rho_b^2)}\vec B_a\nonumber\\
    &=-\vec B_a+\frac{4\rho_b^2}{(\rho_b^2-\rho_a^2)\chi}\vec B_a+\mathcal O(\chi^{-2})\vec B_a.
    \label{eq:cylmain}
\end{align}
The derivation is given in Appendix~\ref{app:cylinder}. For an axial effective field, the infinite cylinder has no end surfaces and produces no induced field in the cavity, $\vec B_{\rm I}=0$. An oblique field can be decomposed into transverse and axial components.

\subsection{Simulations for arbitrary shield geometries}

To extend the analytical results to more experimentally relevant geometries, we use numerical simulations to investigate the response to a spatially uniform effective field at finite magnetic susceptibility. Specifically, we numerically solve Eqs.\,(\ref{lapla-in}) and (\ref{lapla-out}) together with the boundary conditions in Eqs.\,(\ref{bo1}) and (\ref{bo2}) to obtain the magnetic field distribution induced by the magnetization driven by the effective field. To model the system within a finite computational domain, we introduce a large outer boundary to represent the boundary condition at infinity by enclosing the entire simulation region with a spherical surface. This boundary is placed sufficiently far from the magnetic shield such that the artificial boundary does not affect the field distribution in the region of interest. At this outer boundary, we impose a magnetic insulation boundary condition, where the normal component of the magnetic flux density satisfies $\vec n\cdot\vec{B}=0$, approximating the vanishing induced field at spatial infinity. To ensure numerical accuracy, the computational domain is discretized using a refined mesh, with particular attention to the region surrounding the magnetic shield. The mesh is further refined near material interfaces, where strong variations in the induced magnetic fields may occur, in order to accurately capture the field gradients and obtain reliable numerical solutions.

\begin{figure}[!htbp]
\includegraphics[width=0.96\columnwidth]{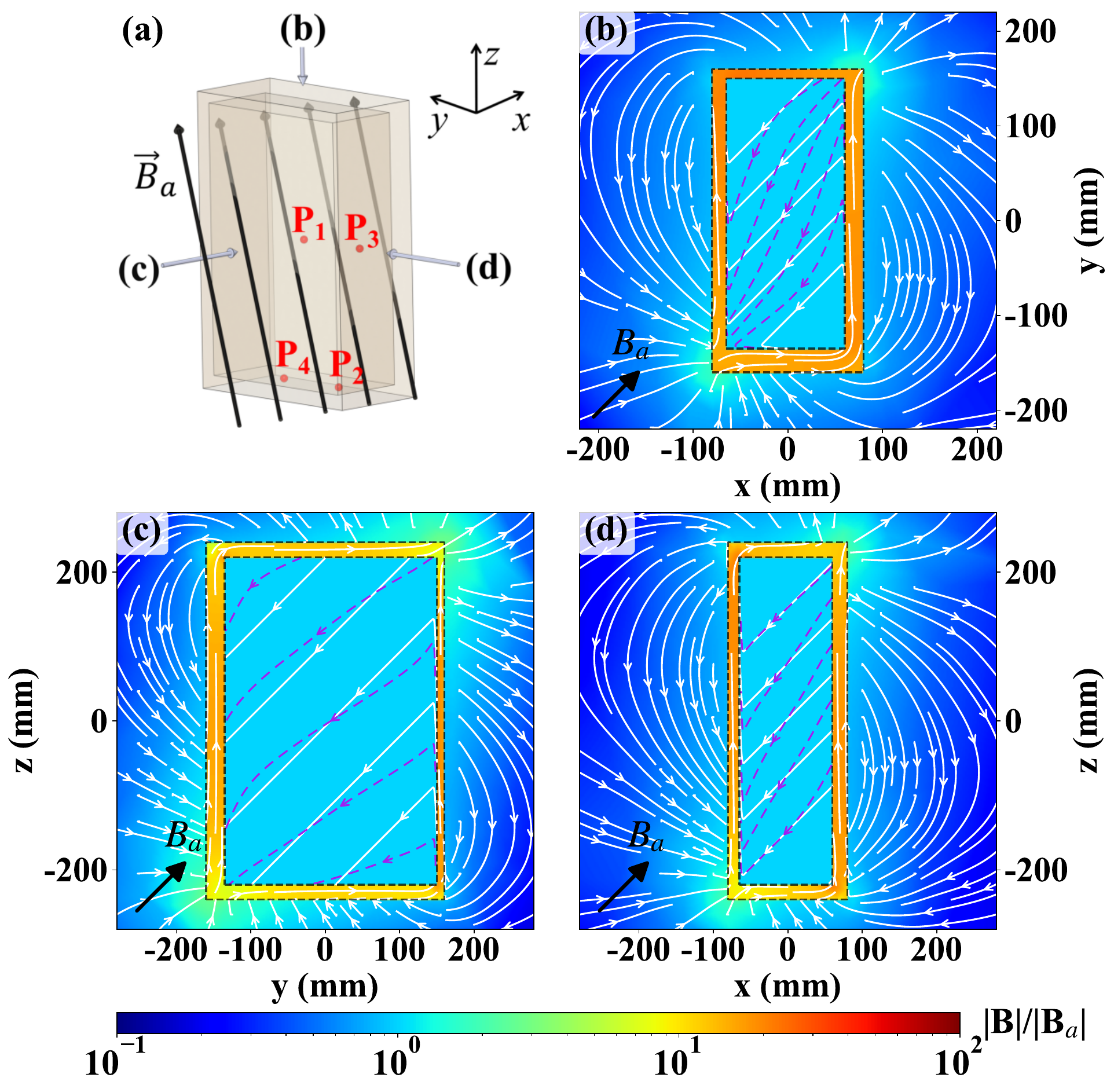}
\caption{Simulation of the axion-induced magnetic response for a rectangular magnetic shell with nonuniform wall thickness. (a) Schematic of the asymmetric shell geometry. The side lengths of the outer rectangular surface are chosen with a ratio of \(1:2:3\), while the thicknesses of the four lateral walls are different. The axion effective magnetic field \(\vec{B}_a\) is taken along the \((1,1,1)\) direction. Four representative points \(P_1\), \(P_2\), \(P_3\), and \(P_4\) inside the cavity are selected for further quantitative analysis. (b)–(d) Three orthogonal views of the simulated magnetic flux density for \(\mu_r=10^4\). The white streamlines indicate the direction of \(\vec{B}\), while the color scale represents the normalized magnitude \(|\vec{B}|/B_a\). The arrows indicate the direction of $\vec{B}_a$. For comparison, the dashed magenta streamlines show the corresponding simulation results for \(\mu_r=5\). In the high-permeability regime, the field inside the cavity is nearly uniform and approaches the limiting behavior \(\vec{B}_{\rm I}\simeq-\vec{B}_a\), despite the asymmetric geometry and nonuniform wall thickness.}
\label{fig:rect}
\end{figure}

We first consider a rectangular shell with nonuniform wall thickness, as illustrated in Fig.~\ref{fig:rect}(a), to examine the robustness of the high-permeability limit in an asymmetric geometry. The side lengths of the outer rectangular surface are chosen with a ratio of $1:2:3$, while the thicknesses of the four lateral walls have a ratio of $2:3:4:5$. The effective field $\vec B_a$ is taken along the $(1,1,1)$ direction. To quantify the position dependence of the response, we select four representative points inside the cavity: $P_1$ at the geometric center, $P_2$ near a corner, $P_3$ near the center of an inner surface, and $P_4$ near an edge.

\begin{figure}[!htbp]
\includegraphics[width=0.96\columnwidth]{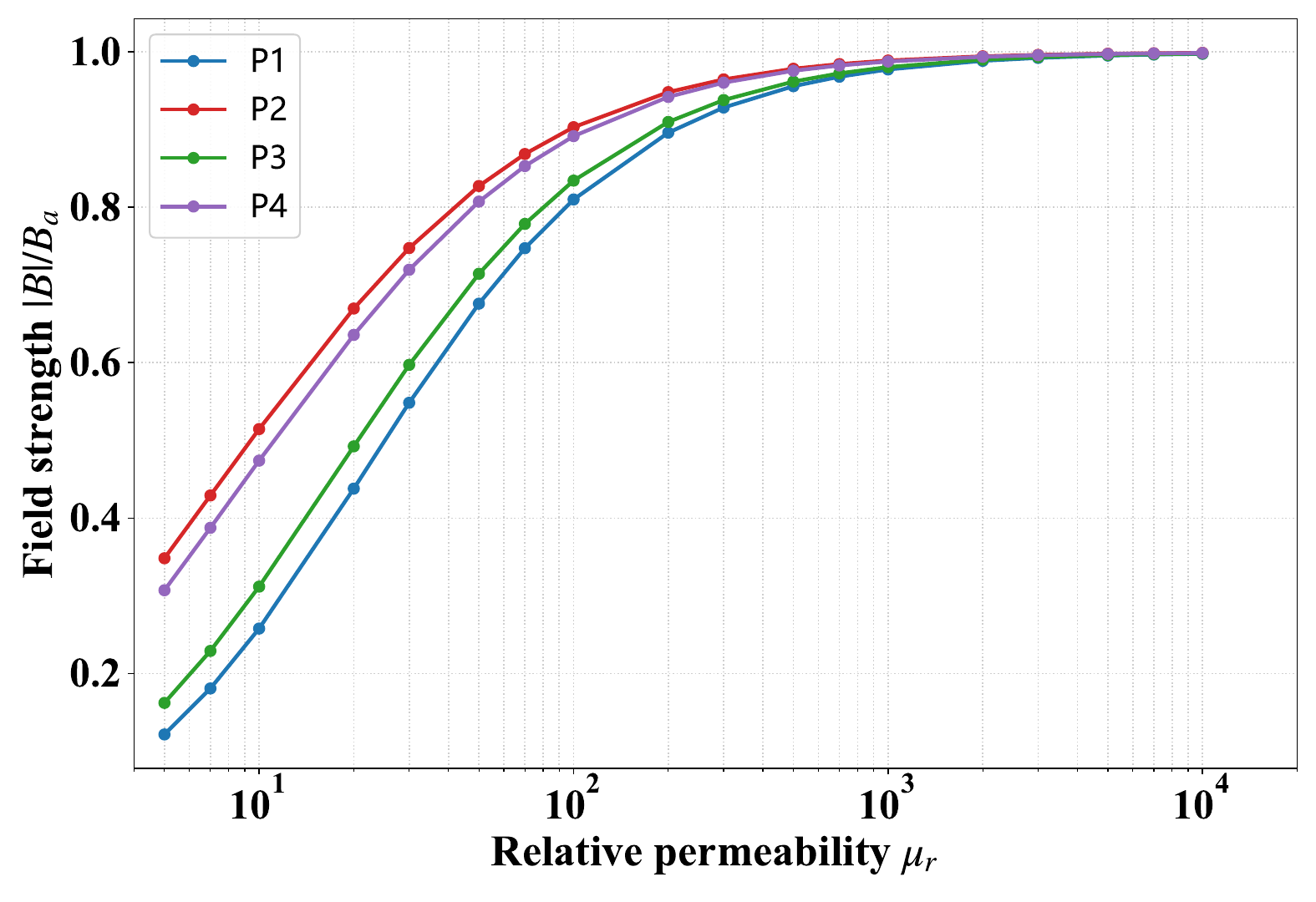}
\caption{Normalized induced field magnitude \(|\vec B_{\rm I}|/B_a\) as a function of the relative permeability \(\mu_r\) at the four representative positions \(P_1\), \(P_2\), \(P_3\), and \(P_4\) shown in Fig.~\ref{fig:rect}(a). All four curves approach unity in the high-permeability limit, consistent with \(\vec{B}_{\rm I}\simeq-\vec{B}_a\). At finite \(\mu_r\), the convergence is position dependent, with \(P_2\) approaching the limiting value most rapidly and \(P_1\) showing the largest deviation.}
\label{fig:diffpos}
\end{figure}

\begin{figure}[!htbp]
\includegraphics[width=0.96\columnwidth]{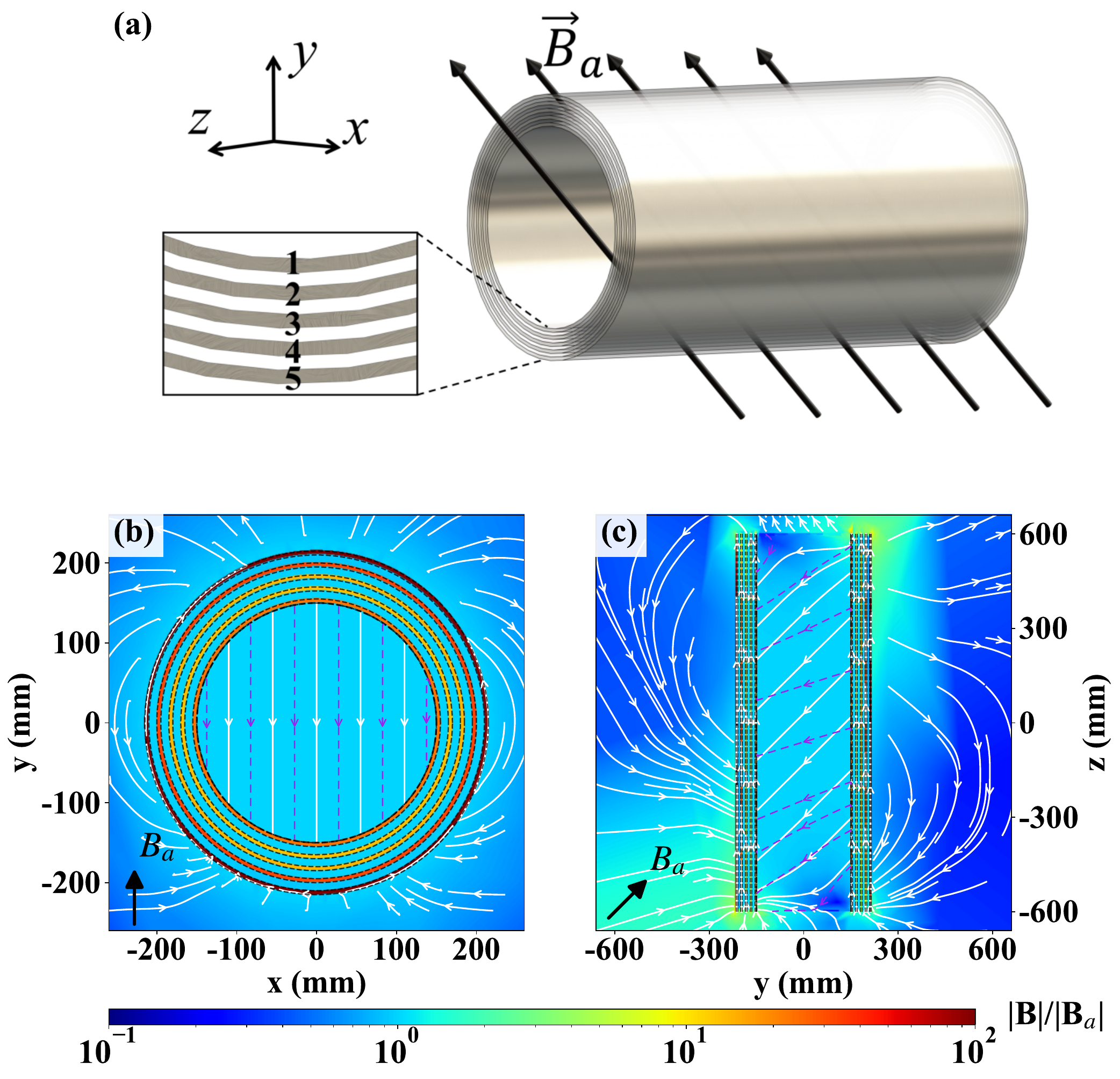}
\caption{Finite-element simulation of the axion-induced magnetic response for a five-layer open-ended cylindrical shell. (a) Schematic of five nested cylindrical magnetic shells (Layers 1–5) with the axion effective field \(\vec{B}_a\) applied obliquely to the cylinder axis. (b) Transverse and (c) longitudinal cross-sectional distributions of the induced magnetic field for \(\mu_r=10^4\). White streamlines indicate the direction of the induced magnetic field \(\vec{B}\), while the color scale represents its normalized magnitude \(|\vec{B}|/|\vec{B}_a|\). The dashed magenta streamlines show the corresponding simulation results for \(\mu_r=5\).}
\label{fig:cyl}
\end{figure}

We next consider a multilayer cylindrical magnetic shield, a geometry widely used in laboratory magnetic shielding systems \cite{fu2022suppression,liang2025space,hu2026transportable}. Here, we investigate how the number of layers affects the induced Maxwell field. As illustrated in Fig.~\ref{fig:cyl}(a), the shield consists of five nested open cylindrical shells, each with thickness $d$ and interlayer spacing $\Delta$. The diameter-to-height ratio of the innermost cylinder is chosen to be $1:4$ to reduce the influence of open-end effects near the central region. The effective field $\vec B_a$ is taken along the $(0,1,1)$ direction. We compare the response at the geometric center for the individual innermost and outermost shells (layers 1 and 5) and for configurations containing successively more nested shells (layers 1--2 through 1--5).

\begin{figure}[!htbp]
\includegraphics[width=0.96\columnwidth]{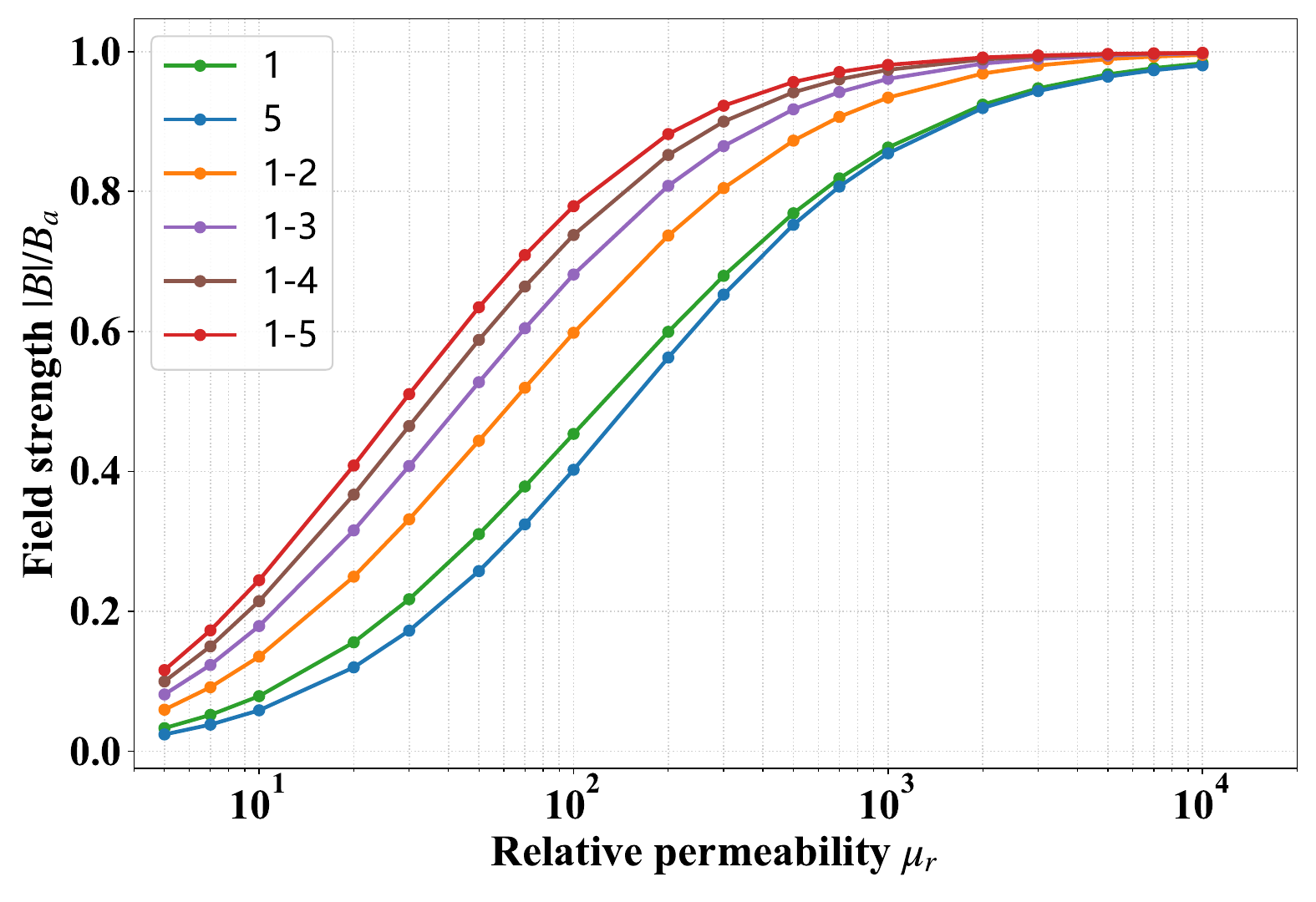}
\caption{Dependence of the axion-induced magnetic response on the relative permeability and number of magnetic layers. The normalized induced field magnitude \(|\vec B_{\rm I}|/B_a\) at the geometric center is shown as a function of the relative permeability \(\mu_r\) for different combinations of the five nested cylindrical shells in Fig.\,\ref{fig:cyl}(a). The labels \(1\) and \(5\) denote the individual innermost and outermost shells, respectively, while \(1\!-\!2\) through \(1\!-\!5\) denote configurations containing successively increasing numbers of nested shells. At finite permeability, the induced field depends strongly on the number of layers, whereas the plotted configurations approach \(|\vec B_{\rm I}|/B_a=1\) as \(\mu_r\) increases.}
\label{fig:difflay}
\end{figure}

Figs.~\ref{fig:rect}(b)--(d) and \ref{fig:cyl}(b),(c) show the field distributions in the two configurations. For $\mu_r=10^4$, the induced field is approximately antiparallel to $\vec B_a$ and approaches its magnitude in the rectangular cavity and near the center of the elongated cylindrical shield. The dashed streamlines for $\mu_r=5$ show substantial deviations in both configurations. The dependence on permeability is quantified in Figs.~\ref{fig:diffpos} and \ref{fig:difflay}. For the rectangular shell, the induced field magnitude approaches $B_a$ most rapidly at $P_2$ near a corner and most slowly at $P_1$ at the center; the spatial differences diminish as $\mu_r$ increases. For the cylindrical geometry, adding layers increases the center response, particularly at low and intermediate permeabilities, whereas the plotted configurations approach similar values at high permeability.

The common trend toward $|\vec B_{\rm I}|/B_a\simeq1$, together with the field directions in the maps, is consistent with the correspondence to conventional shielding established in Sec.~\ref{sec:ordinarymap}. The differences between positions and layer configurations reflect the geometry-dependent residual ordinary field at finite permeability. A magnitude ratio alone, however, does not determine this residual vector field. Moreover, the finite open-ended cylinder may retain leakage even at high permeability, so its numerical results do not establish exact cancellation for arbitrary open shields.

\section{Conclusions}

We have investigated high-permeability magnetic materials as transducers of exotic fields, encompassing effective spin-coupling fields associated with both ultralight dark matter and spin-dependent fifth forces. A Zeeman-equivalent description of the exotic field allows the magnetization response to be modeled using the ordinary susceptibility in the local, linear, quasistatic regime for spin-dominated materials. The resulting magnetostatic equations contain the divergence of the effective field as a volume source, which becomes relevant for finite-range interactions.

Our analytical solution for a spherical shell driven by a monopole--dipole interaction shows that the magnetic response can suppress, reverse, or enhance the spin signal. In the high-permeability limit, the relative signal amplification scales as $(3/2)(\lambda_{\rm C}/r_a)^2e^{r_a/\lambda_{\rm C}}$ for $r_a\gg\lambda_{\rm C}$. More importantly, the induced Maxwell field changes the dominant exponential attenuation from $e^{-R/\lambda_{\rm C}}$ to $e^{-(R-r_a)/\lambda_{\rm C}}$. This motivates placing the magnetic material close to the fifth-force source while using the induced Maxwell field to convey the signal to the detector. At fixed source-to-inner-surface distance no larger than the interaction range, our idealized spherical model yields a maximum absolute signal gain near $r_a\simeq4\lambda_{\rm C}$, relative to the direct interaction at the same source--detector separation. The result concerns signal amplitude rather than sensitivity; finite permeability, magnetic noise and practical geometric constraints must be considered in an experimental implementation.

For connected closed shells driven by a curl-free effective field, the high-permeability response is determined by the effective potential on the inner surface. Complete cancellation throughout the cavity follows if that potential is harmonic, but is impossible for an effective field with nonzero divergence there. In the spatially uniform limit relevant to ultralight axion dark matter, the total spin drive equals the residual ordinary magnetic field for an identical shield in an applied field $\vec B_{\rm ext}=\vec B_a$. The analytical and numerical examples illustrate this correspondence and its finite-permeability and open-end corrections.

These findings highlight the role of magnetic materials as transducers of exotic fields, whose observable response depends on the spatial structure of the effective spin drive. For finite-range fields, magnetic transduction does not remove Yukawa attenuation of the source drive, but it can replace part of the exponentially attenuated direct signal with magnetostatic transmission. For nearly uniform fields, the same mechanism can instead produce a compensating field. The framework applies to the specified effective spin couplings and spatial profiles irrespective of whether the mediator is an axion, and provides a basis for interpreting dark-matter searches and designing new fifth-force detection schemes.

\hspace{5mm}
\begin{acknowledgments}
\noindent{\it Acknowledgements.}
This work was supported by the National Natural Science Foundation of China (Grants Nos. 12447128, 12475106 and T2388102), the China Postdoctoral Science Foundation (Grants No. 2024M760720), the National Key R\&D Program of China (Grant No. 2024YFF0727902), and the Fundamental Research Funds for the Central Universities (Grant No. JZ2025HGTB0176).
\end{acknowledgments}

\bibliographystyle{apsrev4-1}
\bibliography{references}

\clearpage
\appendix
\onecolumngrid
\setcounter{secnumdepth}{2}
\begin{center}
\textbf{\large Supplemental Materials: High-Permeability Magnetic Materials as Transducers of Exotic Fields}
\end{center}
\setcounter{equation}{0}
\setcounter{figure}{0}
\setcounter{table}{0}
\makeatletter
\@removefromreset{equation}{section}
\renewcommand{\theequation}{S\arabic{equation}}
\renewcommand{\thefigure}{S\arabic{figure}}
\renewcommand{\bibnumfmt}[1]{[#1]}
\renewcommand{\citenumfont}[1]{#1}

\section{Spherical-shell solution and general closed-cavity limit}\label{app:yukawa}\label{app:closed}

For the external source in Eq.~(\ref{eq:yukawa}), the effective scalar potential satisfies the modified Helmholtz equation throughout $r<R$. Axial symmetry and regularity at the origin give
\begin{equation}
    \Phi_a(r,\theta)=\sum_{l=0}^{\infty} A_l i_l(r/\lambda_{\rm C})P_l(\cos\theta),
\end{equation}
where $\theta$ is the polar angle measured from the $z$ axis, $i_l$ is the regular modified spherical Bessel function, and $P_l$ is the Legendre polynomial. The expansion coefficients $A_l$ depend on the source strength and position. Different $l$ sectors do not mix across concentric spherical interfaces. Only the dipolar component ($l=1$) contributes to the gradient of the regular cavity potential at the center. Using $i_1(x)=(x\cosh x-\sinh x)/x^2$ and the function $F$ defined in Eq.~(\ref{eq:F}), we write
\begin{equation}
    \Phi_a^{(1)}(r,\theta)=-h_a r F(r/\lambda_{\rm C})\cos\theta,
    \qquad h_a=\frac{B_{a,z}(0)}{\mu_0}=-\frac{A_1}{3\lambda_{\rm C}}.
\end{equation}
To obtain the potential in the magnetic material, substitute Eq.~(\ref{eq:phia}) into Eq.~(\ref{lapla-in}). Rearranging gives
\begin{equation}
    \nabla^2\left(\Phi_{\rm II}+\frac{\chi}{1+\chi}\Phi_a\right)=0.
    \label{eq:splitphi}
\end{equation}
Thus the magnetic potential in region II consists of a solution of Laplace's equation and the particular solution $-\chi\Phi_a/(1+\chi)$. In regions I and III, the magnetic potential satisfies Eq.~(\ref{lapla-out}). For $l=1$, the independent radial solutions of Laplace's equation are $r$ and $r^{-2}$. Requiring regularity at the origin and decay of the induced field at infinity, and including the particular solution in region II, we obtain
\begin{equation}
\begin{split}
    \Phi_{\rm I}^{(1)}&=Ar\cos\theta,\qquad r<r_a,\\
    \Phi_{\rm II}^{(1)}&=\left[Br+\frac{C}{r^2}+\frac{\chi}{1+\chi}h_a rF(r/\lambda_{\rm C})\right]\cos\theta,\qquad r_a<r<r_b,\\
    \Phi_{\rm III}^{(1)}&=\frac{D}{r^2}\cos\theta,\qquad r>r_b.
\end{split}
\end{equation}
Here $A$, $B$, $C$, and $D$ are determined by the two interface conditions. In particular, substituting Eq.~(\ref{eq:phia}) into the normal-field condition, Eq.~(\ref{bo2}), gives
\begin{equation}
    \partial_n\Phi_{\rm out}=(1+\chi)\partial_n\left(\Phi_{\rm II}+\frac{\chi}{1+\chi}\Phi_a\right).
\end{equation}
The particular solution therefore cancels the explicit $\Phi_a$ contribution in this condition, but remains in the potential-continuity condition. Applying both conditions at $r=r_a$ and $r=r_b$ gives
\begin{align}
    A&=B+C/r_a^3+\frac{\chi}{1+\chi}h_a F(r_a/\lambda_{\rm C}),\\
    A&=(1+\chi)(B-2C/r_a^3),\\
    D/r_b^3&=B+C/r_b^3+\frac{\chi}{1+\chi}h_a F(r_b/\lambda_{\rm C}),\\
    -2D/r_b^3&=(1+\chi)(B-2C/r_b^3).
\end{align}
Solving these equations for the cavity coefficient, we obtain
\begin{equation}
    \frac{A}{h_a}=\frac{2\chi\left\{[3+\chi(1-r_a^3/r_b^3)]F(r_a/\lambda_{\rm C})-3F(r_b/\lambda_{\rm C})\right\}}{9(1+\chi)+2\chi^2(1-r_a^3/r_b^3)}.
\end{equation}
Since $\vec B_{\rm I}(0)=-\mu_0 A\hat z$, the normalized field is $B_{{\rm I},z}(0)/B_{a,z}(0)=-A/h_a$, giving Eq.~(\ref{eq:yukawaresponse}). In the high-susceptibility limit $A/h_a\to F(r_a/\lambda_{\rm C})$, so the solution depends only on the inner-boundary value of the dipolar component of the effective potential. The derivation also applies by linearity to a superposition of prescribed Yukawa monopoles outside the shell: each Cartesian dipole component has the same transmission ratio, provided the corresponding component of the net direct effective field is nonzero.

The high-permeability result can be generalized beyond spherical geometry. To establish the general closed-cavity limit, consider a finite, connected magnetic shell of fixed nonzero thickness enclosing a closed cavity, with a smooth effective potential $\Phi_a$ in the material and cavity. For $\chi>0$, Eqs.~(\ref{lapla-in})--(\ref{bo2}) follow from minimizing the functional
\begin{equation}
    \int_{\mathbb R^3}|\nabla\Phi|^2\,dV+\chi\int_{\rm shell}|\nabla(\Phi+\Phi_a)|^2\,dV,
    \label{eq:energy}
\end{equation}
with the induced field vanishing at infinity and a fixed potential gauge. This follows by taking the first variation: the integrand in the material gives $(1+\chi)\nabla^2\Phi=-\chi\nabla^2\Phi_a$, whereas the interface term gives Eq.~(\ref{bo2}) with $\vec B_a=-\mu_0\nabla\Phi_a$. The potential is continuous across each interface.

A continuous finite-energy trial potential equal to $-\Phi_a$ in the material and extended into the vacuum regions gives an upper bound independent of $\chi$. Hence $\nabla(\Phi_{\rm II}+\Phi_a)\to0$ in the shell in the mean-square sense as $\chi\to\infty$. For a connected shell with regular boundaries, the trace of $\Phi_{\rm II}+\Phi_a$ on the inner surface approaches a spatial constant (up to the potential gauge), by the Poincar\'e inequality and the trace theorem. Continuity of potential therefore implies
\begin{equation}
    \Phi_{\rm I}+\Phi_a=\mathrm{const.}\qquad\text{on the inner surface}
\end{equation}
in the high-permeability limit. Inside the cavity, $\nabla^2\Phi_{\rm I}=0$. If $\Phi_a$ is harmonic there as well, uniqueness of the Dirichlet problem implies that the sum is constant throughout the cavity, giving $\vec B_{\rm I}\to-\vec B_a$. Otherwise, the same boundary condition leaves a generally nonzero gradient in the cavity interior. This argument requires a closed cavity; it does not impose a constant total potential across openings in a finite open shield.

\section{Solution of Laplace’s Equation in Ellipsoidal Coordinates}

We consider a triaxial ellipsoid with semi-axes \(a>b>c\) and introduce the standard triaxial ellipsoidal coordinates \((\lambda,\mu,\nu)\) \cite{hobson1931theory}. The three coordinates are defined as the three roots \(s=\lambda,\mu,\nu\) of
\begin{equation}
    \frac{x^2}{a^2+s}+\frac{y^2}{b^2+s}+\frac{z^2}{c^2+s}=1.
    \label{c-def}
\end{equation}
Surfaces of constant \(\lambda\), \(\mu\), and \(\nu\) correspond to confocal ellipsoids, one-sheet hyperboloids, and two-sheet hyperboloids, respectively. Their coordinate ranges are $\lambda\ge -c^2,-c^2\ge\mu\ge -b^2,-b^2 \ge\nu\ge -a^2$. Defining \(\alpha=-a^2\), \(\beta=-b^2\), and \(\gamma=-c^2\), the transformation between ellipsoidal and Cartesian coordinates can be written as
\begin{equation}
\begin{split}
    x^{2}=\frac{(\lambda-\alpha)(\mu-\alpha)(\nu-\alpha)}{(\alpha-\beta)(\alpha-\gamma)}, \\
    y^{2}=\frac{(\lambda-\beta)(\mu-\beta)(\nu-\beta)}{(\beta-\alpha)(\beta-\gamma)}, \\
    z^{2}=\frac{(\lambda-\gamma)(\mu-\gamma)(\nu-\gamma)}{(\gamma-\alpha)(\gamma-\beta)}.
\end{split}
\end{equation}
In a general orthogonal curvilinear coordinate system \((q_1,q_2,q_3)\), the Laplacian of the scalar potential is \cite{arfken2011mathematical}
\begin{equation}\label{laplace}
    \nabla ^2\Phi =\frac{1}{h_1h_2h_3}\sum_{i=1}^3{\frac{\partial}{\partial q_i}\left( \frac{h_1h_2h_3}{h_{i}^{2}}\frac{\partial \Phi}{\partial q_i} \right)},
\end{equation}
where \(h_i\) are the corresponding scale factors. For triaxial ellipsoidal coordinates, these scale factors are
\begin{equation}
\begin{split}
    &h_{\lambda}=\left[ \left( \frac{\partial x}{\partial \lambda} \right) ^2+\left( \frac{\partial y}{\partial \lambda} \right) ^2+\left( \frac{\partial z}{\partial \lambda} \right) ^2 \right] \\
    &\ \ \ \ =\frac{1}{2}\left[ \frac{\left( \lambda -\mu \right) \left( \lambda -\nu \right)}{\left( a^2+\lambda \right) \left( b^2+\lambda \right) \left( c^2+\lambda \right)} \right] ^{\frac{1}{2}},\\
    &h_{\mu}=\frac{1}{2}\left[ \frac{\left( \mu -\lambda \right) \left( \mu -\nu \right)}{\left( a^2+\mu \right) \left( b^2+\mu \right) \left( c^2+\mu \right)} \right] ^{\frac{1}{2}},\\
    &h_{\nu}=\frac{1}{2}\left[ \frac{\left( \nu -\mu \right) \left( \nu -\lambda \right)}{\left( a^2+\nu \right) \left( b^2+\nu \right) \left( c^2+\nu \right)} \right] ^{\frac{1}{2}}.
\end{split}
\end{equation}
Substitution of these scale factors into the Laplace equation $\nabla ^2\Phi=0$ yields a separable differential equation in \((\lambda,\mu,\nu)\). Introducing the product ansatz
\begin{align}
    \Phi(\lambda,\mu,\nu)=\Lambda(\lambda)M(\mu)N(\nu),
\end{align}
separates the original partial differential equation into three Lam\'e equations. Writing $P(t)=(t+a^2)(t+b^2)(t+c^2)$, the separated functions $U(t)$ satisfy
\begin{equation}
    4P(t)U''(t)+2P'(t)U'(t)=[n(n+1)t+\kappa]U(t),
\end{equation}
where $t=\lambda,\mu,\nu$ and $\kappa$ is a separation constant (with dimensions of length squared).
The three equations share the same separation constants \cite{Whittaker_Watson_1996}. Their mutually compatible solutions constitute the ellipsoidal harmonics. For each harmonic degree \(n\), the separation constants admit \(2n+1\) independent angular eigenmodes, labeled by \(i=1,\ldots,2n+1\). For each mode \((n,i)\), the separated angular solutions are denoted by \(F_{n,i}(\mu)\) and \(G_{n,i}(\nu)\), corresponding to the \(\mu\)- and \(\nu\)-dependent Lamé equations, respectively. Since both \(\mu\) and \(\nu\) vary over finite intervals, physically admissible solutions must remain finite throughout their respective coordinate domains. This regularity requirement selects the regular angular Lamé functions and excludes the singular solutions. In contrast to the angular coordinates, the radial coordinate \(\lambda\) labels confocal ellipsoidal surfaces and extends to infinity. For each mode \((n,i)\), the radial Lamé equation therefore admits two linearly independent solutions with different radial behavior. We denote these by \(E_{n,i}(\lambda)\) and \(\tilde E_{n,i}(\lambda)\), corresponding to the first- and second-kind radial ellipsoidal functions, respectively. Which of these solutions is retained depends on the physical region and the associated regularity condition: the solution regular toward the interior is used in the inner region, whereas the solution with the appropriate decay at large \(\lambda\) is used in the exterior region. Within a finite shell bounded by two ellipsoidal surfaces, both radial solutions are generally allowed. The general harmonic expansion of the scalar potential can therefore be written as
\begin{equation}
\begin{split}
    \Phi \left( \lambda ,\mu ,\nu \right) &=\sum_{n=0}^{\infty}\sum_{i=1}^{2n+1}\left[ A_{ni}E_{n,i}\left( \lambda \right) +B_{ni}\tilde{E}_{n,i} \left( \lambda \right) \right] F_{n,i}\left( \mu \right) G_{n,i}\left( \nu \right).
\end{split}
\end{equation}

\section{Magnetic Response of a Triaxial Ellipsoidal Shell}\label{app:ellipsoid}

We now apply the ellipsoidal harmonic expansion of the preceding appendix to a confocal triaxial magnetic shell. The surfaces $\lambda=\lambda_a$ and $\lambda=\lambda_b$ ($\lambda_b>\lambda_a$) define its inner and outer boundaries. As in Sec.~\ref{sec:uniform}, we consider a spatially uniform effective field and first take it along the $z$ principal axis, $\vec B_a=B_a\hat z$.

The regularity conditions and the shell boundaries divide the space into three regions: the inner cavity \(\lambda<\lambda_a\), the magnetic shell \(\lambda_a<\lambda<\lambda_b\), and the exterior region \(\lambda>\lambda_b\). For a spatially uniform axion effective field \(\vec{B}_a=B_a\hat{z}\) that induces the magnetization of the shell, the boundary driving term has the angular dependence of the first-order (\(n=1\)) ellipsoidal harmonic associated with the $z$ coordinate. The \(n=1\) modes are the ellipsoidal counterparts of the Cartesian functions \(x\), \(y\), and \(z\), representing three independent modes associated with the three Cartesian directions. Since the inducing magnetization \(\vec{M}_a=\chi\vec{B}_a/\mu_0\) is oriented along the \(z\) axis, only the \(z\)-like \(n=1\) mode is excited. The \(x\)- and \(y\)-like \(n=1\) modes, as well as all higher-order (\(n\geq2\)) harmonics, are therefore absent. Consequently, the three regions share the same angular dependence, which we denote by \(\Psi_z(\mu,\nu)=F_{1,z}(\mu)G_{1,z}(\nu)\). The Cartesian coordinate \(z\) can be expressed in terms of this harmonic as 
\begin{align}
    z=C_zE_1\left( \lambda \right) \Psi _z\left( \mu ,\nu \right)
    \label{zs}
\end{align}
with \(C_z\) being the normalization factor. The remaining \(\lambda\)-dependent part is further constrained by requiring $\Phi$ to be regular throughout the cavity, and the magnetic field generated by the axion-induced magnetization to vanish at spatial infinity, \(\vec{H}=-\nabla\Phi\rightarrow0\) as \(\lambda\rightarrow\infty\). The potentials therefore reduce to
\begin{equation}
\begin{split}
    &\Phi_{\rm I} \left( \lambda <\lambda _a \right) =AE_1\left( \lambda \right) \Psi_z \left( \mu ,\nu \right),\\
    &\Phi_{\rm II} \left( \lambda _a<\lambda <\lambda _b \right) =\left[ BE_1\left( \lambda \right) +C\tilde{E}_1\left( \lambda \right) \right] \Psi_z \left( \mu ,\nu \right),\\
    &\Phi_{\rm III} \left( \lambda >\lambda _b \right) =D\tilde{E}_1\left( \lambda \right) \Psi_z \left( \mu ,\nu \right).
\end{split}
\end{equation}
Defining $h_a=B_a/\mu_0$, and applying the material--air interface boundary conditions in Eqs.\,(\ref{bo1}) and (\ref{bo2}) at the inner and outer surfaces, \(\lambda=\lambda_a\) and \(\lambda=\lambda_b\), respectively, the coefficients are obtained as
\begin{equation}\label{cof_ell}
\begin{split}
    A=&\frac{C_z\chi ^2h_a}{\Delta}\left( E_{1}^{'}\left( \lambda _a \right) \tilde{E}_{1}^{'}\left( \lambda _b \right) -E_{1}^{'}\left( \lambda _b \right) \tilde{E}_{1}^{'}\left( \lambda _a \right) \right) \\
    &+\frac{C_z\chi h_a}{\Delta}\ \frac{\tilde{E}_{1}^{'}\left( \lambda _b \right) E_1\left( \lambda _b \right) \tilde{E}_1\left( \lambda _a \right) E_{1}^{'}\left( \lambda _a \right)}{E_1\left( \lambda _a \right) \tilde{E}_1\left( \lambda _b \right)}\\
    &-\frac{C_z\chi h_a}{\Delta}\tilde{E}_{1}^{'}\left( \lambda _a \right) E_{1}^{'}\left( \lambda _b \right)  ,\\
    B=&\frac{C_z\chi ^2h_a}{\Delta}\left( E_{1}^{'}\left( \lambda _a \right) \tilde{E}_{1}^{'}\left( \lambda _b \right) -E_{1}^{'}\left( \lambda _b \right) \tilde{E}_{1}^{'}\left( \lambda _a \right) \right) \\
    &-\frac{C_z\chi h_a}{\Delta}E_{1}^{'}\left( \lambda _b \right) \left( \tilde{E}_{1}^{'}\left( \lambda _a \right) -\frac{E_{1}^{'}\left( \lambda _a \right) \tilde{E}_1\left( \lambda _a \right)}{E_1\left( \lambda _a \right)} \right)  ,\\
    C=&\frac{C_z\chi h_a}{\Delta}E_{1}^{'}\left( \lambda _a \right) \left( \frac{\tilde{E}_{1}^{'}\left( \lambda _b \right) E_1\left( \lambda _b \right)}{\tilde{E}_1\left( \lambda _b \right)}-E_{1}^{'}\left( \lambda _b \right) \right) ,\\
    D=&\frac{C_z\chi ^2h_a}{\Delta}\frac{E_1\left( \lambda _b \right)}{\tilde{E}_1\left( \lambda _b \right)}\left( E_{1}^{'}\left( \lambda _a \right) \tilde{E}_{1}^{'}\left( \lambda _b \right) -E_{1}^{'}\left( \lambda _b \right) \tilde{E}_{1}^{'}\left( \lambda _a \right) \right) \\
    &+\frac{C_z\chi h_a}{\Delta}\frac{E_1\left( \lambda _b \right) E_{1}^{'}\left( \lambda _b \right) E_{1}^{'}\left( \lambda _a \right) \tilde{E}_1\left( \lambda _a \right)}{\tilde{E}_1\left( \lambda _b \right) E_1\left( \lambda _a \right)}\\
    &-\frac{C_z\chi h_a}{\Delta}E_{1}^{'}\left( \lambda _b \right) E_{1}^{'}\left( \lambda _a \right) \\
    &+\frac{C_z\chi h_a}{\Delta}\frac{\tilde{E}_{1}^{'}\left( \lambda _b \right) E_1\left( \lambda _b \right) E_{1}^{'}\left( \lambda _a \right)}{\tilde{E}_1\left( \lambda _b \right)}\\
    &-\frac{C_z\chi h_a}{\Delta}\frac{E_1\left( \lambda _b \right) E_{1}^{'}\left( \lambda _b \right) \tilde{E}_{1}^{'}\left( \lambda _a \right)}{\tilde{E}_1\left( \lambda _b \right)},
\end{split}
\end{equation}
where
\begin{equation}
\begin{split}
    \Delta =&\chi ^2E_{1}^{'}\left( \lambda _a \right) \tilde{E}_{1}^{'}\left( \lambda _b \right) \\
    &-\left( \left( \chi +1 \right) \tilde{E}_{1}^{'}\left( \lambda _a \right) -\frac{E_{1}^{'}\left( \lambda _a \right) \tilde{E}_1\left( \lambda _a \right)}{E_1\left( \lambda _a \right)} \right) \\
    &\times \left( \left( \chi +1 \right) E_{1}^{'}\left( \lambda _b \right) -\frac{\tilde{E}_{1}^{'}\left( \lambda _b \right) E_1\left( \lambda _b \right)}{\tilde{E}_1\left( \lambda _b \right)} \right),
\end{split}
\end{equation}
Here, the prime denotes differentiation with respect to $\lambda$, i.e., $E_{1}^{'}\left( \lambda \right) =\D E_1/\D \lambda, \tilde{E}_{1}^{'}\left( \lambda \right) =\D \tilde{E}_1/\D \lambda$. Therefore, using the relation Eq.\,(\ref{zs}), the internal scalar potential takes the form
\begin{equation}
    \Phi_{\rm I}\left( \lambda <\lambda _a \right) =AE_1\left( \lambda \right) \Psi _z\left( \mu,\nu \right) =\frac{A}{C_z}z.
\end{equation}
Using $\vec B_{\rm I}=-\mu_0\nabla\Phi_{\rm I}$, the exact field follows from the coefficient $A$. We first collect the geometry-dependent terms in this expression as
\begin{equation}\label{coefficients}
\begin{split}
    \mathcal{A}&=E_{1}^{'}\left( \lambda _a \right) \tilde{E}_{1}^{'}\left( \lambda _b \right) -E_{1}^{'}\left( \lambda _b \right) \tilde{E}_{1}^{'}\left( \lambda _a \right) ,\\
    \mathcal{B}&=\frac{\tilde{E}_{1}^{'}\left( \lambda _b \right) E_1\left( \lambda _b \right) \tilde{E}_1\left( \lambda _a \right) E_{1}^{'}\left( \lambda _a \right)}{E_1\left( \lambda _a \right) \tilde{E}_1\left( \lambda _b \right)}\\
    &-\tilde{E}_{1}^{'}\left( \lambda _a \right) E_{1}^{'}\left( \lambda _b \right) ,\\
    \mathcal{C}&=-2\tilde{E}_{1}^{'}\left( \lambda _a \right) E_{1}^{'}\left( \lambda _b \right) +\frac{\tilde{E}_{1}^{'}\left( \lambda _a \right) \tilde{E}_{1}^{'}\left( \lambda _b \right) E_1\left( \lambda _b \right)}{\tilde{E}_1\left( \lambda _b \right)}\\
    &+\frac{E_{1}^{'}\left( \lambda _a \right) \tilde{E}_1\left( \lambda _a \right) E_{1}^{'}\left( \lambda _b \right)}{E_1\left( \lambda _a \right)} ,\\
    \mathcal{D}&=-\tilde{E}_{1}^{'}\left( \lambda _a \right) E_{1}^{'}\left( \lambda _b \right) +\frac{\tilde{E}_{1}^{'}\left( \lambda _a \right) \tilde{E}_{1}^{'}\left( \lambda _b \right) E_1\left( \lambda _b \right)}{\tilde{E}_1\left( \lambda _b \right)}\\
    &+\frac{E_{1}^{'}\left( \lambda _a \right) \tilde{E}_1\left( \lambda _a \right) E_{1}^{'}\left( \lambda _b \right)}{E_1\left( \lambda _a \right)}\\
    &-\frac{E_{1}^{'}\left( \lambda _a \right) \tilde{E}_1\left( \lambda _a \right) \tilde{E}_{1}^{'}\left( \lambda _b \right) E_1\left( \lambda _b \right)}{E_1\left( \lambda _a \right) \tilde{E}_1\left( \lambda _b \right)}.
\end{split}
\end{equation}
The exact result is then Eq.~(\ref{ellsol}). For $\chi\gg1$, it can be expanded in powers of $1/\chi$ as
\begin{equation}\label{ellsol_app}
\begin{split}
     \vec{B}_{\rm I}\left( \lambda <\lambda _a \right) &=-\vec{B}_a\sum_{n=0}^{\infty}{\alpha _n\left( \frac{1}{\chi} \right) ^n}\\
     &=-\vec{B}_a-\frac{\mathcal{B}-\mathcal{C}}{\mathcal{A}}\chi ^{-1}\vec{B}_a+\mathcal{O}\left( \chi ^{-2} \right) \vec{B}_a.
\end{split}
\end{equation}
Here the coefficients \(\alpha_n\) are determined by the following recurrence relation:
\begin{align}\label{recurrence}
    \alpha _0=1,\alpha _1&=\frac{\mathcal{B}-\mathcal{C}}{\mathcal{A}},\alpha _n=-\frac{\mathcal{C}}{\mathcal{A}}\alpha _{n-1}-\frac{\mathcal{D}}{\mathcal{A}}\alpha _{n-2}\quad (n\geq2),
\end{align}

The above derivation assumes a spatially uniform axion effective field aligned with the \(z\) principal axis of the triaxial ellipsoid, \(\vec{B}_a=B_a\hat{z}\). The corresponding solutions for fields aligned with the \(x\) or \(y\) principal axes can be obtained analogously by permuting the three principal axes. Since both the governing equations and the interface boundary conditions are linear in the axion effective field, the response to an arbitrary uniform field, $\vec{B}_a=B_a^x\hat{x}+B_a^y\hat{y}+B_a^z\hat{z}$, is given by the linear superposition of the three principal-axis solutions. Thus Eq.\,(\ref{ellsol}) is applied separately to each principal-axis component, using the corresponding geometry-dependent coefficients. The corresponding reductions to prolate spheroidal and spherical geometries are given in Appendix~\ref{app:limits}.

\section{Reduction to Prolate Spheroidal and Spherical Geometries}\label{app:limits}

In this section, we demonstrate how the general solution for a triaxial ellipsoidal shell reduces to the axisymmetric spheroidal case and, further, to the spherical limit. We first consider the prolate spheroidal shell, obtained as the axisymmetric limit of the triaxial ellipsoid, in which the two shorter semi-axes become equal, \(a=b<c\), with the symmetry axis taken along the \(z\) direction (after relabeling the principal axes of the triaxial geometry). We focus on the radial ellipsoidal coordinate \(\lambda\), which labels the family of confocal ellipsoidal surfaces and, according to Eq.~(\ref{c-def}), satisfies
\begin{equation}
    \frac{x^2+y^2}{a^2+\lambda}+\frac{z^2}{c^2+\lambda}=1.
    \label{psc}
\end{equation}
Since the corresponding triaxial ellipsoidal coordinate system becomes degenerate, we consider the standard prolate spheroidal coordinates $(\xi,\eta,\varphi)$, which are defined by
\begin{align}
    x &= f\sqrt{\xi^2-1}\sqrt{1-\eta^2}\cos\varphi,\\
    y &= f\sqrt{\xi^2-1}\sqrt{1-\eta^2}\sin\varphi,\\
    z &= f\xi\eta,
\end{align}
where $f=\sqrt{c^2-a^2}$ is the focal length, with \(\xi\ge1\), \(-1\le\eta\le1\), and \(0\le\varphi<2\pi\). Surfaces of constant \(\xi\) are confocal prolate spheroids and satisfy
\begin{equation}
    \frac{x^2+y^2}{f^2(\xi^2-1)}+\frac{z^2}{f^2\xi^2}=1.
\end{equation}
Comparing this expression with Eq.\,(\ref{psc}) gives
\begin{equation}
    \lambda=f^2\xi^2-c^2.
    \label{lamfxic}
\end{equation}
Thus, \(\xi\) is a reparameterization of the ellipsoidal coordinate \(\lambda\) in the axisymmetric limit, rather than an additional geometric parameter. For the first-kind radial Lamé function of degree one $E_1(\lambda)$, we have \cite{hobson1931theory}
\begin{equation}
    E_1(\lambda)=N_E\sqrt{\lambda+c^2},
    \qquad
    E_1'(\lambda)=\frac{N_E}{2\sqrt{\lambda+c^2}},
\end{equation}
where \(N_E\) is an arbitrary normalization constant and the prime denotes differentiation with respect to \(\lambda\). Eq.~(\ref{lamfxic}) gives $\D/\D\lambda=(2f^2\xi)^{-1}\D/\D\xi$. Using this relation, these expressions become
\begin{equation}
    E_1=N_E f\xi,
    \qquad
    E_1'=\frac{N_E}{2f\xi},
\end{equation}
The corresponding second-kind radial Lamé function $\tilde{E}_1(\lambda)$ is \cite{hobson1931theory}
\begin{equation}
    \tilde E_1=\frac{N_{\tilde E}}{f^2}\left[\frac{\sqrt{\lambda+c^2}}{f}\ln\left(\frac{\sqrt{\lambda+c^2}+f}{\sqrt{\lambda+c^2}-f}\right)-2\right],
\end{equation}
where \(N_{\tilde E}\) is an arbitrary normalization constant. Substituting \(\sqrt{\lambda+c^2}=f\xi\), this expression reduces to
\begin{align}
    \tilde E_1&=\frac{2N_{\tilde E}}{f^2}Q_1(\xi),\quad Q_1(\xi)=\frac{\xi}{2}\ln\left(\frac{\xi+1}{\xi-1}\right)-1. \\
    \tilde E_1'&=\frac{N_{\tilde E}}{f^4\xi}Q_1'(\xi), \quad Q_1'(\xi)=\D Q_1(\xi)/\D\xi.
\end{align}
Under this reduction, the coefficients $\mathcal{A}$, $\mathcal{B}$, $\mathcal{C}$, and $\mathcal{D}$ defined in Eq.\,(\ref{coefficients}) reduce to
\begin{equation}
\begin{split}
    &\mathcal{A}=\mathcal{N}\left[Q_1'(\xi_b)-Q_1'(\xi_a)\right],\\
    &\mathcal{B}=\mathcal{N}\left[\frac{Q_1(\xi_a)Q_1'(\xi_b)\xi_b}{Q_1(\xi_b)\xi_a}-Q_1'(\xi_a)\right],\\
    &\mathcal{C}=\mathcal{N}\left[-2Q_1'(\xi_a)+\frac{Q_1(\xi_a)}{\xi_a}+\frac{Q_1'(\xi_a)Q_1'(\xi_b)\xi_b}{Q_1(\xi_b)}\right],\\
    &\mathcal{D}=\mathcal{N}\left[ -Q_{1}^{'}\left( \xi _a \right) + \frac{Q_{1}^{'}\left( \xi _a \right) Q_{1}^{'}\left( \xi _b \right) \xi _b}{Q_1\left( \xi _b \right)}+\frac{Q_1\left( \xi _a \right)}{\xi _a}-\frac{Q_1\left( \xi _a \right) Q_{1}^{'}\left( \xi _b \right) \xi _b}{Q_1\left( \xi _b \right) \xi _a} \right],
\end{split}
\end{equation}
where \(\xi_a\) and \(\xi_b\) denote the constant-\(\xi\) values corresponding to the inner and outer spheroidal surfaces of the shell, respectively. The common factor is
\begin{equation}
    \mathcal{N}=\frac{N_E N_{\tilde{E}}}{2f^5\xi_a\xi_b}.
\end{equation}

We finally consider the spherical limit, obtained by letting the major semi-axis approach the common value of the two minor semi-axes, such that $c=a=b$ and $f=\sqrt{c^2-a^2}=0$. To obtain a finite radial coordinate in this limit, we define
\begin{equation}
r\equiv f\xi,
\end{equation}
which remains finite as $f\rightarrow0$ and $\xi\rightarrow\infty$. Comparing the \(z\) coordinate in the spherical limit, \(z=f\xi\eta\rightarrow r\eta\), with the spherical-coordinate relation \(z=r\cos\theta\), we obtain $\eta\rightarrow\cos\theta$. Using the prolate spheroidal expressions above, the two independent solutions reduce to
\begin{align}
    E_1&= N_E r,\quad E_1'=\frac{N_E}{2r}, \\
    \tilde{E}_1&=\frac{2N_{\tilde{E}}}{3r^2},\quad \tilde{E}_1'=-\frac{2N_{\tilde{E}}}{3r^4},
\end{align}
where we have used the asymptotic behavior of $Q_1(\xi)$ and $Q_1'(\xi)$. The coefficients
$\mathcal{A}$, $\mathcal{B}$, $\mathcal{C}$, and $\mathcal{D}$ in Eq.\,(\ref{coefficients}) reduce to
\begin{equation}
\begin{split}
    \mathcal{A}=\frac{N_E N_{\tilde{E}}}{3}\frac{r_b^3-r_a^3}{r_a^4r_b^4},\quad
    \mathcal{B}=0, \quad
    \mathcal{C}=\frac{3N_E N_{\tilde{E}}}{2r_a^4r_b}, \quad
    \mathcal{D}=\frac{3N_E N_{\tilde{E}}}{2r_a^4r_b}.
\end{split}
\end{equation}
Accordingly, the general ellipsoidal result in Eq.~(\ref{ellsol}) reduces in the spherical limit to
\begin{equation}
\begin{split}
     \vec{B}_{\rm I}\left( r <r _a \right)=-\vec{B}_a+\frac{9r_{b}^{3}}{2\left( r_{b}^{3}-r_{a}^{3} \right)}\chi ^{-1}\vec{B}_a+\mathcal{O}\left( \chi ^{-2} \right) \vec{B}_a,
\end{split}
\end{equation}
where \(r_a\) and \(r_b\) denote the inner and outer radii of the spherical shell, respectively.

\section{Solution of Laplace’s Equation in Cylindrical Coordinates}

For an infinitely long cylindrical geometry, it is convenient to work in cylindrical coordinates \((\rho,\phi,z)\). The Laplace equation for the magnetic scalar potential is \cite{arfken2011mathematical}
\begin{equation}
    \nabla ^2\Phi =\frac{1}{\rho}\frac{\partial}{\partial \rho}\left( \rho \frac{\partial \Phi}{\partial \rho} \right) +\frac{1}{\rho ^2}\frac{\partial ^2\Phi}{\partial \phi ^2}+\frac{\partial ^2\Phi}{\partial z^2}=0.
\end{equation}
For the induced field of an infinitely long cylinder under a uniform transverse drive, the scalar potential may be taken to be independent of the \(z\) coordinate, so that \(\partial\Phi/\partial z=0\). The Laplace equation therefore reduces to the two-dimensional form
\begin{equation}
    \frac{1}{\rho}\frac{\partial}{\partial \rho}\left( \rho \frac{\partial \Phi}{\partial \rho} \right) +\frac{1}{\rho ^2}\frac{\partial ^2\Phi}{\partial \phi ^2}=0.
    \label{sLa}
\end{equation}
To solve this equation, we use the separation ansatz
\begin{equation}
    \Phi \left( \rho,\phi \right) =R\left( \rho \right) \Psi \left( \phi \right).
\end{equation}
Substituting this expression into Eq.\,(\ref{sLa}) gives
\begin{equation}
    \frac{\rho}{R}\frac{\D}{\D\rho}\left( \rho \frac{\D R}{\D \rho} \right) +\frac{1}{\Psi}\frac{\D^2\Psi}{\D\phi ^2}=0.
\end{equation}
Since the first term depends only on \(\rho\) and the second term depends only on \(\phi\), they must be equal to opposite separation constants. Imposing the periodicity condition \(\Psi(\phi+2\pi)=\Psi(\phi)\) restricts the separation constant to \(m^2\) with \(m=0,1,2,\ldots\). The angular equation is therefore
\begin{equation}
    \frac{d^2\Psi}{d\phi ^2}=-m^2\Psi
\end{equation}
with the general solution
\begin{equation}\label{solangular}
    \Psi(\phi) =C_m\cos \left( m\phi \right) +D_m\sin \left( m\phi \right).
\end{equation}
The corresponding radial equation is
\begin{equation}
    \rho ^2\frac{d^2R}{d\rho ^2}+\rho \frac{dR}{d\rho}=m^2R.
\end{equation}
For \(m=0\), the general solution is
\begin{equation}\label{solradial0}
    R\left( \rho \right) =A_0+B_0\ln \rho.
\end{equation}
For \(m\geq1\), the radial equation is an Euler equation. Taking a power-law solution \(R(\rho)=\rho^\alpha\) gives $\alpha ^2=m^2$, and hence \(\alpha=\pm m\). The general radial solution is therefore
\begin{equation}\label{solradial1}
    R\left( \rho \right) =A_m\rho^m+B_m\rho^{-m}.
\end{equation}
Combining the radial and angular solutions, the general solution of the two-dimensional Laplace equation in cylindrical coordinates can be written as
\begin{equation}\label{phicyl}
\begin{split}
    \Phi(\rho,\phi)={}&A_0+B_0\ln\rho+\sum_{m=1}^{\infty}\big[ (A_m\rho^m+B_m\rho^{-m})\cos(m\phi) \\
    &\hspace{6em}+(C_m\rho^m+D_m\rho^{-m})\sin(m\phi)\big].
\end{split}
\end{equation}

\section{Magnetic Response of an Infinitely Long Cylindrical Shell}\label{app:cylinder}

We apply Eq.~(\ref{phicyl}) to an infinite cylindrical shell with inner and outer radii $\rho_a$ and $\rho_b$. For a uniform transverse field $\vec B_a=B_a\hat x$, only the $m=1$, $\cos\phi$ mode is driven, since $x=\rho\cos\phi$. Regularity at $\rho=0$ and decay of the induced field as $\rho\to\infty$ then give the three regional potentials
\begin{equation}
\begin{split}
    &\Phi _{\rm I}\left( \rho<\rho_a \right) =A\rho \cos \phi,\\
    &\Phi _{\rm II}\left( \rho_a<\rho<\rho_b \right) =\left( B\rho +C\rho ^{-1} \right) \cos \phi,\\
    &\Phi _{\rm III}\left( \rho>\rho_b \right) =D\rho ^{-1}\cos \phi.
\end{split}
\end{equation}
Applying the boundary conditions in Eqs.\,(\ref{bo1}) and (\ref{bo2}) at the inner and outer interfaces, \(\rho=\rho_a\) and \(\rho=\rho_b\), respectively, and defining $h_a=B_a/\mu_0$, we obtain
\begin{equation}
\begin{split}
    &A=\frac{\left( \rho _{a}^{2}-\rho _{b}^{2} \right) \chi}{\left( \rho _{a}^{2}-\rho _{b}^{2} \right) \chi ^2-4\rho _{b}^{2}\chi -4\rho _{b}^{2}}\chi h_a,\\
    &B=\frac{\left( \rho _{a}^{2}-\rho _{b}^{2} \right) \chi -2\rho _{b}^{2}}{\left( \rho _{a}^{2}-\rho _{b}^{2} \right) \chi ^2-4\rho _{b}^{2}\chi -4\rho _{b}^{2}}\chi h_a,\\
    &C=\frac{2\rho _{a}^{2}\rho _{b}^{2}}{\left( \rho _{a}^{2}-\rho _{b}^{2} \right) \chi ^2-4\rho _{b}^{2}\chi -4\rho _{b}^{2}}\chi h_a,\\
    &D=\frac{\rho _{b}^{2}\left( \rho _{a}^{2}-\rho _{b}^{2} \right) \left( \chi +2 \right)}{\left( \rho _{a}^{2}-\rho _{b}^{2} \right) \chi ^2-4\rho _{b}^{2}\chi -4\rho _{b}^{2}}\chi h_a.
\end{split}
\end{equation}
In the high-permeability limit, \(\chi\gg1\), the magnetic field inside the shell cavity can be expanded in powers of \(1/\chi\) as
\begin{equation}
\begin{split}
    \vec{B}_{\rm I}\left( \rho <\rho _a \right) &=-\vec{B}_a\sum_{n=0}^{\infty}{\beta _n\left( \frac{1}{\chi} \right) ^n}\\
    &=-\vec{B}_a-\frac{4\rho _{b}^{2}}{\rho _{a}^{2}-\rho _{b}^{2}}\chi ^{-1}\vec{B}_a+\mathcal{O}\left( \chi ^{-2} \right) \vec{B}_a.
\end{split}
\end{equation}
where the coefficients \(\beta_n\) are determined by
\begin{align}
    \beta _0=1,\ \beta _1=&\frac{4\rho _{b}^{2}}{\rho _{a}^{2}-\rho _{b}^{2}},\ \beta _n=\frac{4\rho _{b}^{2}}{\rho _{a}^{2}-\rho _{b}^{2}}\left( \beta _{n-1}+\beta _{n-2} \right).
\end{align}

For a uniform axial effective field, $\nabla\cdot\vec M_a=0$ in the material and $\vec M_a\cdot\vec n=0$ at the cylindrical interfaces. There is no demagnetizing field, and the cavity response is $\vec B_{\rm I}=0$.

\end{document}